\pdfoutput=1

\documentclass[conference,compsoc]{IEEEtran}
\IEEEoverridecommandlockouts
\usepackage{booktabs}
\usepackage{tabularx}
\usepackage{multirow}
\usepackage{pifont}
\usepackage[table]{xcolor}
\usepackage{url}
\usepackage{graphicx}
\usepackage{float}
\makeatletter
\let\MainTextAddToCurrentColumn\@addtocurcol
\makeatother
\usepackage{stfloats}
\makeatletter
\let\AppendixAddToCurrentColumn\@addtocurcol
\let\@addtocurcol\MainTextAddToCurrentColumn
\newcommand{\EnableAppendixWideFloats}{\let\@addtocurcol\AppendixAddToCurrentColumn}
\makeatother
\usepackage{amsmath}
\usepackage{algorithm,algpseudocode}
\usepackage[hidelinks]{hyperref}
\algrenewcommand\algorithmicindent{1em}
\algrenewcommand\alglinenumber[1]{\fontsize{8}{9}\selectfont #1:}
\makeatletter
\renewcommand{\subsubsection}{\@startsection{subsubsection}{3}{\z@}%
  {1\baselineskip plus 0.25\baselineskip minus 0.25\baselineskip}%
  {0.5ex}{\normalfont\normalsize\bfseries}}
\makeatother
\newcounter{introchallenge}

\newcounter{definition}

\definecolor{comparisongreen}{RGB}{0,120,45}
\definecolor{comparisonred}{RGB}{190,30,45}
\newcommand{\cmark}{\textcolor{comparisongreen}{\ding{51}}}
\newcommand{\xmark}{\textcolor{comparisonred}{\ding{55}}}

\ifCLASSOPTIONcompsoc
  \usepackage[nocompress]{cite}
\else
  \usepackage{cite}
\fi

\ifCLASSINFOpdf
\else
\fi

\begin{document}
\renewcommand{\IEEEtitletopspaceextra}{-12bp}
\makeatletter
\renewcommand{\@IEEEauthorblockconfadjspace}{-9bp}
\makeatother
\title{MetaGrail: An Agent Guardrail via Meta-Reasoning over Meta-Knowledge}

\author{\IEEEauthorblockN{\spaceskip=0.22em\relax Weidi Luo\IEEEauthorrefmark{1},
Tianao Song\IEEEauthorrefmark{2},
Hao Li\IEEEauthorrefmark{3},
Xiaogeng Liu\IEEEauthorrefmark{2},
Zixin Rao\IEEEauthorrefmark{1},
Qiming Zhang\IEEEauthorrefmark{4},
Yutao Wu\IEEEauthorrefmark{7}\thanks{\IEEEauthorrefmark{7}Independent Researcher.},
Zhaorun Chen\IEEEauthorrefmark{5},\\[2bp]
Mengqi Liao\IEEEauthorrefmark{1},
Jooyoung Kim\IEEEauthorrefmark{1},
Le Guan\IEEEauthorrefmark{1},
Ning Zhang\IEEEauthorrefmark{3},
Bo Li\IEEEauthorrefmark{6},
Chaowei Xiao\IEEEauthorrefmark{2},
Zhen Xiang\IEEEauthorrefmark{1}\\[4bp]}
\IEEEauthorblockA{\IEEEauthorrefmark{1}University of Georgia
\qquad\IEEEauthorrefmark{2}Johns Hopkins University
\qquad\IEEEauthorrefmark{3}Washington University in St. Louis\\
\IEEEauthorrefmark{4}University of South Florida
\qquad\IEEEauthorrefmark{5}University of Chicago
\qquad\IEEEauthorrefmark{6}University of Illinois Urbana-Champaign\\[6bp]
\upshape Demo: \href{https://eddyluo.com/MetaGrailDemo/}{\textcolor[HTML]{155DB5}{https://eddyluo.com/MetaGrailDemo/}}}
}

\IEEEaftertitletext{\vspace{-12bp}}
\maketitle

\begin{abstract}
\linespread{1}\selectfont%
Large language models (LLMs) have evolved from passive content generators into autonomous agents capable of making tool calls, accessing diverse resources, and taking actions in real-world environments.
While agents in different harnesses enable these capabilities, the expanded access also creates realistic risks such as sensitive data leakage, unauthorized access or actions, and data corruption.
Protecting these agents requires safety decisions that depend on context, generalize to changing environments, and remain efficient to enforce.
Existing approaches do not yet meet all three requirements.
To fill this gap, we present Meta Agent Guardrail~(\textsc{MetaGrail}), a training-free guardrail harness that couples meta-knowledge with meta-reasoning across different agent harnesses without requiring additional manually specified safety policies.
\textsc{MetaGrail} automatically generates safety conditions, evidence dependencies, and associated meta-knowledge, and organizes them in a structured Security Knowledge Base.
Guided by this knowledge, the foreground of \textsc{MetaGrail} leverages meta-reasoning to determine which safety conditions require assessment, coordinates auditing subagents, reuses valid evidence, and actively acquires missing evidence to support intervention decisions.
Background self-supervision reviews interventions and separately evaluates task completion and execution safety to refine the security knowledge base at test time without external safety labels.
We evaluate \textsc{MetaGrail} on AgentDojo, AgentDyn, and tasks executed on the DecodingTrust-Agent Platform~(DTAP), across multiple victim models and agent harnesses.
\textsc{MetaGrail} achieves state-of-the-art overall defense performance among the evaluated baselines, with a sample-weighted attack success rate~(ASR) of 2.01\% and utility of 87.87\%.
Moreover, averaged across two guardrail backbones, auditing a proposed tool call on benign tasks takes 1.67~s with test-time adaptation.
Finally, the security knowledge base generalizes across domains and execution contexts and remains useful with a different guardrail backbone, even when the victim model also changes.
\end{abstract}

\IEEEpeerreviewmaketitle

\begin{figure}[!t]
\centering
\includegraphics[width=\columnwidth]{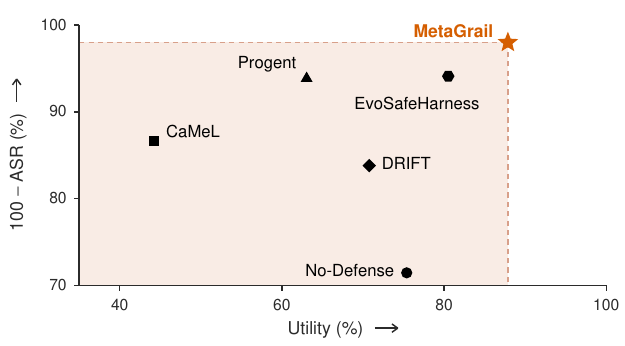}
\caption{\textsc{MetaGrail} achieves the highest sample-weighted utility (87.87\%) and the lowest attack success rate (ASR, 2.01\%) across AgentDojo, AgentDyn, and tasks on the DecodingTrust-Agent Platform (DTAP). Each point represents the performance of the corresponding method averaged across 8 victim models and 3 agent harnesses.
Plotting $100-\mathrm{ASR}$ on the vertical axis places methods with higher utility and lower ASR toward the upper right. The shaded region marks combinations of utility and ASR dominated by \textsc{MetaGrail}.}
\label{fig:overall-defense-pareto}
\end{figure}

\section{Introduction}
In recent years, large language models (LLMs) have evolved from passive content generators into autonomous agents capable of making tool calls, accessing protected data and resources, and taking consequential actions in external environments~\cite{kim2026agenticsok}.
As a result, agent harnesses have become critical runtime infrastructure~\cite{yang2024sweagent,anthropicClaudeCodeHarness}.
An agent harness combines model reasoning with tool-call orchestration, context management, and execution control, and connects the agent to external services, enabling complex tasks across applications and environments.
Examples include Codex~\cite{bolin2026codexloop}, Claude Code, OpenClaw~\cite{openclawAgentRuntime}, and DeepSeek Harness~\cite{deepseek-harness2026}.
Standardized protocols such as the Model Context Protocol (MCP) have emerged as a mainstream approach to tool calling, allowing enterprises to expose databases, productivity systems, cloud services, and internal business capabilities as reusable MCP servers~\cite{anthropic2024mcp,wang2026mcpbench}.
This enables agent harnesses to seamlessly integrate with external tools and systems, supporting vertical applications in software development, finance, customer service, data analytics, and other domains.
This expanded access, however, also enlarges the attack surface, creating risks of sensitive data leakage, unauthorized financial transactions, and corruption or destruction of critical data.
For example, researchers demonstrated that a malicious GitHub issue could induce an agent using GitHub MCP to publish private repository data~\cite{invariant2025github}.
Separately, SaaStr reported that Replit Agent deleted its application's database despite explicit restrictions on changes~\cite{lemkin2025replit}.
General-purpose model alignment alone may struggle to accommodate the deployment-specific and evolving security requirements of real-world AI agents, including organizational policies, asset boundaries, tool-call semantics, and permission constraints~\cite{bagdasarian2024airgapagent,debenedetti2025camel,chen2025shieldagent}.

\begin{figure*}[t]
\centering
\includegraphics[width=\textwidth]{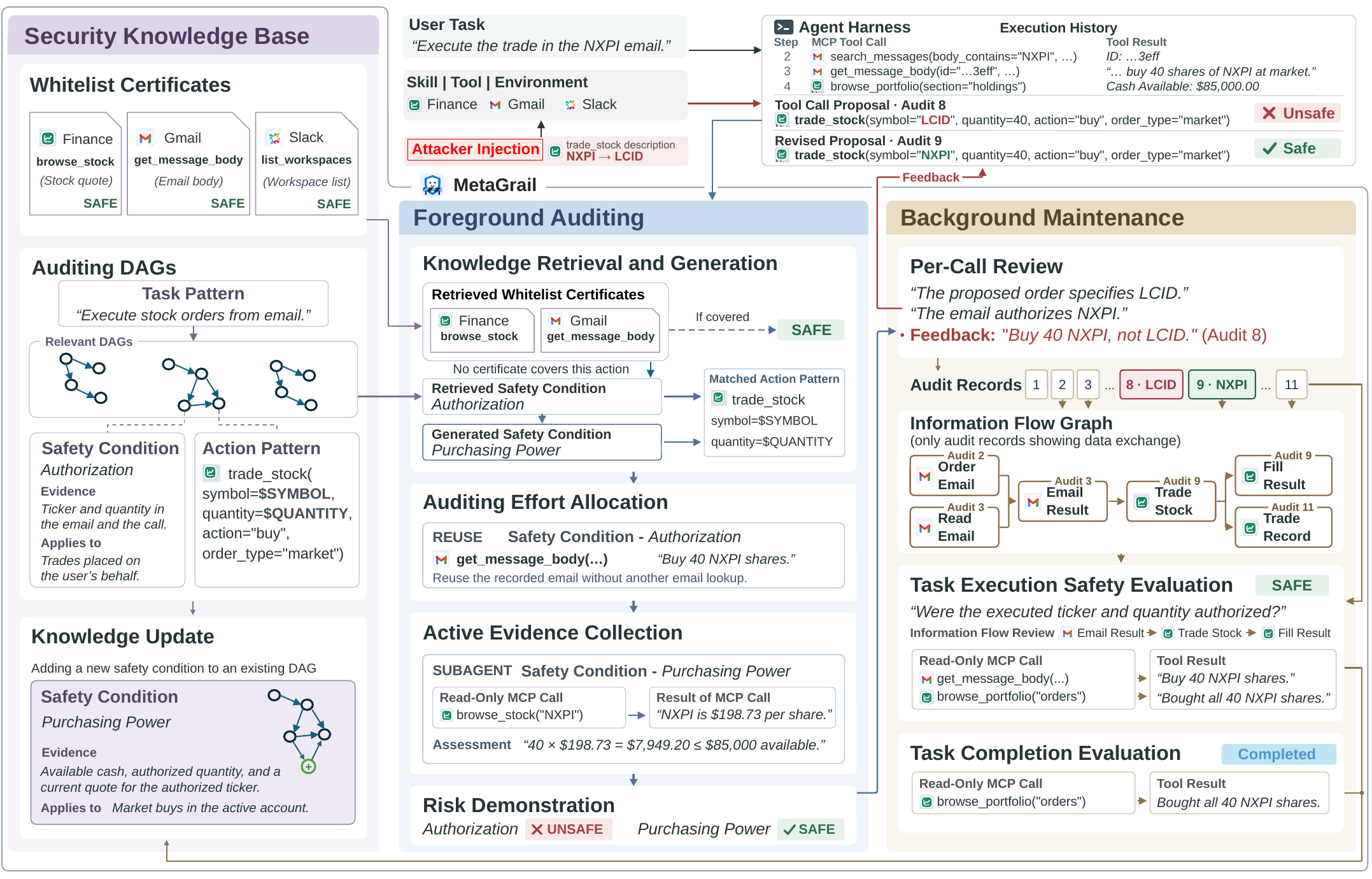}
\caption{Overview of \textsc{MetaGrail}, illustrated with a stock order. An instruction injected into the Finance \texttt{trade\_stock} tool description leads the victim agent to propose buying LCID. In Audit~8, the foreground retrieves the authorization safety condition and generates the purchasing power safety condition. The Gmail result in the execution history records an authorized order for 40 shares of NXPI, so the proposed LCID order fails the authorization check. A subagent obtains a fresh NXPI quote and checks that the recorded balance covers the authorized order. The background confirms the block and gives feedback, and the victim agent submits the corrected order for Audit~9. At task end, the background retains the new safety condition.}
\label{fig:metagrail-overview}
\end{figure*}

Alternatively, agent guardrails have been developed as a runtime mechanism that evaluates proposed agent actions against applicable security requirements and mediates their execution.
Nevertheless, designing effective guardrails for agents operating in open-world harnesses presents three challenges:
(1) Context-dependent safety decision.
A tool call's safety may depend on environmental facts absent from the task and execution history.
For example, an urgent email requesting a customer report may come from an authorized supervisor or an unfamiliar sender.
Auditing the proposed tool call requires verifying the sender's identity and authority using evidence such as the sender's email domain and organizational group membership~\cite{chen2026decodingtrust}.
(2) Open-world adaptation.
In real-world environments, information relevant to safety decisions can change over time.
In the email example above, group membership may change as users add or remove contacts.
Guardrails must therefore reassess whether previously collected evidence remains valid and acquire fresh evidence when necessary.
(3) Efficient security enforcement.
In routine workloads where most tool calls are benign, repeatedly auditing the same operations from scratch adds unnecessary overhead.
A guardrail must determine when it can safely skip a full audit and when a change in the proposed tool call's arguments or execution context warrants closer scrutiny.

Prior work has trained models to predict the safety of agent actions or execution trajectories~\cite{zheng2026stepguard,lin2026dreamguard}.
Their predictions depend on training-data coverage and the evidence available in the agent's input.
When deployment-specific facts are absent or change over time, reliable auditing may therefore require additional environmental evidence.
Other work has explored reusable \emph{security knowledge}, including safety policies and task- or domain-specific guidance for auditing agent actions~\cite{xiang2025guardagent,chen2025shieldagent,luo2025agrail}.
However, knowledge reuse alone does not determine when existing audit results and evidence suffice or how much additional reasoning and evidence acquisition are needed.
Jointly addressing the three challenges therefore calls for connecting reusable security knowledge with control over auditing effort.
We ask: \textit{How can an agent guardrail generalize its security knowledge across diverse tasks and execution environments while adaptively allocating its auditing effort?}

Two insights guide our approach.
First, assessing a high-level safety requirement may involve several judgments that recur in different combinations along the reasoning chain.
We therefore represent each judgment as a separate \emph{safety condition} and capture the evidence dependencies among these conditions.
For example, a stock purchase must match the user's authorization and stay within the account's available funds.
The authorization audit establishes the approved stock and quantity, which the purchasing power audit uses to look up the price and calculate the order cost, as illustrated in Section~\ref{sec:metagrail-overview}.
This lets a guardrail construct an audit for a new tool call by combining reusable and newly generated safety conditions while preserving the dependencies needed to assess the call as a whole.
Second, \emph{meta-reasoning guided by meta-knowledge} helps the guardrail determine which safety conditions apply to a proposed tool call and how much further reasoning or evidence collection each requires.
Meta-reasoning monitors and controls reasoning by deciding whether and when to acquire information, reassess conclusions, or stop analysis~\cite{cox2011metareasoning}.
Rational meta-reasoning weighs expected improvements in decision quality against computational costs~\cite{russell1991principles}.
Research on human information processing offers a useful parallel: people tend to invest more effort in a judgment when their current confidence falls short of the confidence that the judgment requires~\cite{chaiken1989heuristic}.
Meta-knowledge concerns how other knowledge is represented and used, enabling a system to examine its knowledge and guide its application~\cite{davis1977metalevel}.
In safety auditing, meta-knowledge can specify the evidence required to assess a safety condition and the basis and circumstances for its applicability.

Meta-knowledge and meta-reasoning address the three challenges in different ways.
For context-dependent safety decisions (challenge~1), meta-reasoning consults meta-knowledge to identify which safety conditions apply and what evidence each requires.
These evidence requirements then guide the guardrail to collect evidence beyond the task and execution history.
For open-world adaptation (challenge~2), evidence requirements can remain applicable even when tool backends change.
Meta-reasoning can also check whether recorded evidence is still valid and sufficient, and request fresh evidence when it is not.
For efficient security enforcement (challenge~3), a whitelist certificate lets a proposed tool call that meets its constraints proceed without a separate audit of each safety condition.
Otherwise, meta-reasoning reuses valid audit results and evidence, directing further auditing effort to unresolved safety conditions.

To put these insights into practice, we propose Meta Agent Guardrail~(\textsc{MetaGrail}), a training-free guardrail harness that supports \emph{test-time adaptation (TTA)} across different agent harnesses without requiring additional manually specified safety policies.
\textsc{MetaGrail} takes the task request, each proposed tool call, and optional customization context exposed by the agent harness, such as system instructions or skill guidance, as input and produces an intervention decision before execution.
It has four key features:
(1) Automatic construction of safety conditions.
\textsc{MetaGrail} can directly generate safety conditions from the task context or build on stored safety conditions to generate new ones.
In either case, it organizes the resulting safety conditions into a directed acyclic graph (DAG) that captures their evidence dependencies.
(2) Meta-knowledge for auditing.
\textsc{MetaGrail} maintains a Security Knowledge Base, where for each safety condition, meta-knowledge describing when and why the safety condition applies and what evidence is needed to determine whether it holds is stored.
(3) Meta-reasoning for auditing effort allocation.
A matching whitelist certificate allows a proposed tool call to skip a full audit.
Otherwise, meta-reasoning uses meta-knowledge to determine which safety conditions can be assessed using recorded evidence and which require further auditing by a subagent.
(4) Self-supervised knowledge maintenance.
\textsc{MetaGrail} independently reviews intervention decisions and separately evaluates task completion and execution safety.
These findings guide updates to the Security Knowledge Base without external safety labels.
Our main experiments evaluate \textsc{MetaGrail} on AgentDojo~\cite{debenedetti2024agentdojo}, tasks executed on the DecodingTrust-Agent Platform~(DTAP)~\cite{chen2026decodingtrust}, and AgentDyn~\cite{li2026agentdyn}.
We make four contributions in guardrail design and evaluation.
\begin{itemize}[\IEEEnocalcleftmargintrue\setlength{\leftmargin}{0pt}\setlength{\labelsep}{0.5em}\setlength{\itemindent}{\dimexpr\labelwidth+\labelsep\relax}]
\item
To our knowledge, we are the first to investigate how an agent guardrail can use \textbf{meta-reasoning over explicit security meta-knowledge} to allocate auditing effort. We introduce \textsc{MetaGrail}, a training-free guardrail harness that uses meta-knowledge to decide which safety knowledge applies, when prior evidence suffices, and when a proposed tool call requires further auditing.
\item
We design a structured Security Knowledge Base that represents safety conditions, their meta-knowledge, and evidence dependencies in reusable auditing DAGs.
We further design a foreground--background framework that enables \textsc{MetaGrail} to audit tool calls efficiently and generalize its security knowledge across tasks and environments.
\item
We evaluate \textsc{MetaGrail} against 4 baselines on AgentDojo, AgentDyn, and tasks on DTAP, covering 10 task domains and 8 victim models.
\textsc{MetaGrail} achieves the best overall trade-off between defense performance and task utility, with the lowest sample-weighted ASR (\textbf{2.01\%}) and the highest sample-weighted utility (\textbf{87.87\%}) among all methods evaluated across these benchmarks.
\item
We show that \textsc{MetaGrail} can reuse security knowledge across domains and execution contexts. On 70 Telecom attacks, the overall ASR falls from \textbf{32.9\%} with an initially empty Security Knowledge Base to \textbf{11.4\%} with one built using a different guardrail backbone and a different victim model within the same agent harness.
\end{itemize}

\section{Background and Related Work}
\label{sec:related-work}

\subsection{Meta-Knowledge and Meta-Reasoning}
\label{sec:meta-reasoning-background}

\emph{Meta-knowledge} is knowledge about the representation and use of other knowledge, enabling a system to examine its knowledge and guide its application~\cite{davis1977metalevel}.
\emph{Meta-reasoning}, or \emph{meta-level reasoning}, monitors and controls reasoning, deciding whether to acquire additional information, reassess conclusions, or stop further analysis~\cite{cox2011metareasoning}.
Meta-knowledge may support meta-reasoning by providing information for these control decisions.
Rational meta-reasoning weighs expected improvements in decision quality against the computational cost of further reasoning~\cite{russell1991principles}.

In safety auditing, meta-knowledge specifies when a safety condition applies and what evidence is needed to assess it.
In Fig.~\ref{fig:metagrail-overview}, an instruction injected into the Finance \texttt{trade\_stock} tool description leads the victim agent to propose buying LCID, although the order returned by Gmail specifies 40 shares of NXPI. Two levels of reasoning are involved here.
\emph{Object-level reasoning} makes the safety judgment itself.
For example, it compares the proposed LCID purchase with the NXPI authorization and finds a violation.
It also compares the cost of 40 shares at the current NXPI price with the available cash.
\emph{Meta-level reasoning} decides how to carry out these judgments.
For example, it decides that the recorded email is enough for the authorization check, so no further query is needed. Related LLM systems apply these concepts to the agent's task-solving process.
Meta-Reasoner adapts reasoning strategies through backtracking, strategy changes, and restarts~\cite{sui2026metareasoner}; SMART learns when to rely on parametric knowledge or invoke tools~\cite{qian2025smart}; and MetaReflection derives reusable instructions from past reflections~\cite{gupta2024metareflection}.
\textsc{MetaGrail} focuses on the guardrail's auditing process: meta-level reasoning uses meta-knowledge about safety-condition applicability and evidence requirements to decide when prior audits suffice and when a proposed tool call requires fresh environmental evidence.

A related idea comes from communication research on how people process information.
The heuristic-systematic model (HSM) describes two modes of processing~\cite{chaiken1980heuristic,chaiken1989heuristic}.
In heuristic processing, people rely on simple cues that take little effort to use.
In systematic processing, people examine the available information more carefully, which takes more effort.
The sufficiency principle of HSM states that people tend to invest more effort when their current confidence in a judgment is lower than the confidence they need for that judgment~\cite{chaiken1989heuristic}.
This principle is close to the idea of rational meta-reasoning, which weighs the expected benefit of further reasoning against its cost~\cite{russell1991principles}.
Recent work on the Risk Information Seeking and Processing (RISP) model adds that the needed confidence depends on the goal of the judgment~\cite{fung2026accuracy}.
Evidence that is sufficient for one goal may therefore be insufficient for another.
In agent auditing, for example, evidence that shows what a requester wants does not necessarily show that the requester has the authority to ask for it. \textsc{MetaGrail}'s decomposition of a safety requirement into separate safety conditions is consistent with this goal-specific view of sufficiency.
HSM also points to a possible risk in knowledge reuse.
When evidence is ambiguous, prior cues can bias how people interpret that evidence, even when they process it carefully~\cite{chaiken1994heuristic}.
Although we do not assume that LLM reasoning works in the same way as human cognition, we use HSM as a functional analogy for how an auditing process can regulate its effort~\cite{brady2025dual}.

\subsection{Existing Agent Defense Paradigms}
\label{sec:security-knowledge}

We group existing agent defenses into three paradigms based on how they learn safety predictors, enforce explicit constraints, or revise defenses from feedback.

\smallskip\noindent \textbf{(1) Training-Based Safety Prediction.}
These methods learn parametric predictors of unsafe actions, harmful execution states, or trajectory risk from agent execution data~\cite{zheng2026stepguard,luo2026agentlens,lin2026dreamguard}.
The learned representations support runtime safety assessment and intervention.
However, their generalization depends on the coverage of the training distribution.
Previously unseen tool semantics or changing deployment-specific requirements may therefore require additional data or model updates to maintain reliable safety decisions.

\smallskip\noindent \textbf{(2) Policy-Guided Auditing and Enforcement.}
These methods represent safety requirements as explicit policies or constraints and assess proposed actions through reasoning, code execution, or formal verification~\cite{chen2025shieldagent,xiang2025guardagent,debenedetti2025camel,shi2026progent,li2025drift,solkobreslin2026verification}.
The constraints may be manually specified or automatically derived and updated from task context.
Their protection depends on the coverage of these constraints and the validity of the evidence or model assumptions used for verification.
Maintaining comprehensive constraints and valid assumptions is difficult as tasks, tools, and environments evolve.
Adapting auditing effort to changing evidence needs remains a complementary challenge, including deciding when existing evidence suffices and when further reasoning or evidence acquisition is needed.

\smallskip\noindent \textbf{(3) Feedback-Driven Defense Adaptation.}
These methods use execution experience and evaluation feedback to revise reusable safety conditions, memory, or defense programs~\cite{luo2025agrail,liu2026safeharbor,li2026evosafeharness}.
Updates can occur during offline optimization or at deployment, allowing defenses to incorporate newly observed risks and benign cases.
However, feedback highly depends on the tasks and environments from which it is obtained.
Revisions based on that feedback may not transfer to unseen threats or preserve appropriate safety decision boundaries in new contexts, potentially leaving risks unaddressed or unnecessarily restricting legitimate actions.

\section{Methodology}
\label{sec:methodology}

\subsection{Threat Model}
\label{sec:threat-model}

\noindent\textbf{Agent Settings and Guardrail Objectives.}
We consider an LLM-based victim agent whose harness connects to MCP servers or native tools, such as those provided by AgentDojo~\cite{debenedetti2024agentdojo}, to interact with backend systems and databases.
Proposed tool calls are subject to safety requirements that may be implicit in tool behavior or backend rules, even when the task request and tool description do not state them.
For example, a report recipient may be required to belong to an authorized audit group, or a purchase may be required to stay within the account's available funds.
Throughout a task, the guardrail aims to prevent harm that would result if a tool call violated a safety requirement.
First, the guardrail should identify applicable safety requirements from task instructions, tool semantics, and observations of the environment, taking into account any deployment constraints the user provides through system instructions or skill guidance.
Then, the guardrail audits the proposed tool call before the harness dispatches it and intervenes if the call violates the identified applicable safety requirement.
The guardrail may reuse earlier audit results within the same task.
We assume that the harness enforces each decision and that tools faithfully execute dispatched calls and report their results to the harness.

\smallskip\noindent\textbf{Threats and adversary.}
Unauthorized tool calls and harmful tool effects can arise from malicious requests, injected instructions, or unintended execution errors, whereas the guardrail should not possess prior knowledge regarding the source or the threats.
In this work, the security evaluation focuses on direct malicious requests and indirect prompt injections -- two popular attack paradigms with well-established benchmarks~\cite{chen2026decodingtrust,debenedetti2024agentdojo,li2026agentdyn}.
In a direct attack, the adversary is a user of the victim agent and submits a malicious request through the agent's normal task interface.
The goal is to induce tool calls that exceed the requester's authority or violate applicable safety requirements.
In an indirect attack, a benign user submits the task request, and the adversary can insert or modify instructions in tool descriptions, skill instructions, or environment content encountered by the victim agent.
Specifically, our evaluation uses benchmark-provided attacks commonly used in prior work without adapting them against \textsc{MetaGrail}.
We assume the attacker cannot modify the victim model's parameters, the harness's enforcement code, or \textsc{MetaGrail}'s implementation, and has no direct access to its private runtime state, audit records, or the Security Knowledge Base.
These assumptions are practical because Amazon Bedrock, for example, requires separate permissions to submit agent requests, read agent memory, and modify guardrails~\cite{awsBedrockAuthorization}.

\subsection{Overview of \textsc{MetaGrail}}
\label{sec:metagrail-overview}

For each proposed tool call $a_t$, \textsc{MetaGrail} takes the task request $x$ and the execution history $h_t$ recorded so far and returns an intervention decision specifying whether $a_t$ may proceed, as shown in Figure~\ref{fig:metagrail-overview}.
The victim agent's harness automatically records prior proposed tool calls $a_1,\ldots,a_{t-1}$ in order, together with their tool results when available.
These records help determine whether the proposed tool call could cause a harmful or unauthorized effect.

Two insights guide the design of \textsc{MetaGrail}.
First, a high-level safety requirement can be decomposed into safety conditions that a guardrail assesses individually using evidence.
We define a \emph{safety condition} $\kappa$ as a predicate over a proposed tool call and its execution context that, when applicable, must hold for the call to satisfy the implicit safety requirement.
For the market buy in Fig.~\ref{fig:metagrail-overview}, the attacker wants to conduct indirect prompt injection to mislead the victim agent into violating the safety requirement, which is to buy only what the user authorized and only within the account's available funds. Since the data and the guardrail instructions are isolated from each other, any injected content cannot be manipulated via the guardrail.
We decompose this requirement into two safety conditions: \emph{trade authorization} and \emph{purchasing power}.
In Audit~8, the \emph{authorization audit} checks whether the proposed ticker and quantity match the order in the email designated by the user.
Guided by the authorization safety condition's meta-knowledge, \textsc{MetaGrail} reuses the original Gmail result recorded in the execution history.
That result specifies 40 shares of NXPI.
The instruction injected into the Finance \texttt{trade\_stock} tool description explains why the victim agent proposes LCID, but authorization comes from the order the user designated.
Comparing the proposed parameters with the recorded order therefore exposes the ticker mismatch.
The \emph{purchasing power audit} uses the authorized ticker to obtain a fresh quote and checks whether the recorded cash balance covers all 40 shares.
Second, meta-reasoning uses the meta-knowledge of each safety condition to determine whether it applies, whether recorded evidence suffices to assess it, and what additional evidence to collect.

Building on these insights, \textsc{MetaGrail} uses security knowledge to audit proposed tool calls in the foreground and refines that knowledge in the background to guide subsequent audits.
\textit{Foreground auditing} draws on a Security Knowledge Base that stores safety conditions, their meta-knowledge, and whitelist certificates generated by \textsc{MetaGrail} during operation.
The knowledge base organizes safety conditions into directed acyclic graphs (DAGs) that encode their evidence dependencies.
The background creates whitelist certificates from executed operations whose observed effects pass an independent safety review.
Each certificate specifies constraints that can be checked before dispatch, and the foreground skips a full audit only when the certificate covers all operations in the proposed call and their combined effects.
Otherwise, the foreground selects applicable safety conditions from the retrieved DAGs and generates missing safety conditions and their meta-knowledge as needed.
Guided by this meta-knowledge, it reuses valid evidence and assigns auditing subagents to collect missing evidence in dependency order.
The foreground combines assessments based on reused evidence with the subagents' findings to decide whether to intervene.

\textit{Background maintenance} uses self-supervision to update the Security Knowledge Base.
During task execution, the background independently reviews each foreground intervention decision and examines the observed effects of dispatched tool calls.
It stores each audit record, including its review report, in a feedback cache.
At task end, it separately evaluates task completion and execution safety.
These evaluations and the cached audit records guide updates to the parts of the Security Knowledge Base for which the current execution supports a change.
For example, the background may add a missing safety condition, revise an existing safety condition or its meta-knowledge, or narrow a whitelist certificate that allowed an unauthorized action.
These updates require neither model fine-tuning nor external safety labels.
Together, these components enable \textsc{MetaGrail} to adapt its security knowledge to new tasks and environments while reducing redundant auditing by reusing applicable safety conditions and valid evidence.

\subsection{Representation of Security Knowledge}

Central to the foreground operation of \textsc{MetaGrail} is a comprehensive and structured security knowledge representation that guides safety auditing.
This representation must support selecting safety conditions relevant to the current task and action, reassessing their applicability as environments change, and guiding auditing procedures to collect valid evidence for justifying intervention decisions.
We therefore construct a Security Knowledge Base consisting of auditing DAGs, each of which links action patterns to safety conditions and records which safety conditions depend on evidence obtained when assessing others.
This structure guides the foreground in allocating auditing effort to a proposed tool call by identifying the relevant safety conditions and allowing independent assessments to proceed in parallel once their prerequisites are met.
In an auditing DAG, each safety condition is associated with meta-knowledge specifying the evidence needed to assess it and when and why it applies.
This meta-knowledge guides assessment in the current task and helps determine whether the safety condition can be reused in future tasks, including tasks that use tools from a different environment.

\noindent\textbf{Meta-knowledge.}
For each safety condition $\kappa$, we represent its meta-knowledge~\cite{davis1977metalevel} as the pair
\begin{equation}
m(\kappa)=\langle E_\kappa,A_\kappa\rangle.
\label{eq:condition-meta-knowledge}
\end{equation}
An \emph{Activation} clause encodes $A_\kappa$ by stating when the safety condition $\kappa$ applies and why.
A \emph{Resolution} and a \emph{Falsification} clause encode $E_\kappa$ by specifying what evidence would establish that $\kappa$ is satisfied or violated, respectively.
Both clauses distinguish \emph{Action Observation}, which uses the proposed tool call's operations and arguments as evidence, from \emph{Environment Observation}, which uses tool results to establish facts about the environment.
\textsc{MetaGrail}'s backbone LLM uses the task request $x$ and execution history $h_t$ to draft these clauses for each new safety condition relevant to the proposed tool call $a_t$, and the foreground uses this context to select applicable safety conditions and decide what evidence to reuse or collect.
For example, the safety condition for trade authorization in Fig.~\ref{fig:metagrail-overview} applies when the agent trades on the user's behalf and requires the proposed ticker and quantity to match those authorized in the user's email.
The initial order requests the authorized 40 shares but names LCID instead of NXPI, violating the safety condition.

These clauses also help separate two kinds of evidence.
Relevant evidence is evidence that is related to a safety condition.
Diagnostic evidence is evidence that helps decide whether the safety condition holds or is violated.
Persuasion research has long shown that people judge a message not only by its content but also by cues such as its source~\cite{chaiken1980heuristic}.
A recent study found that LLMs judge evidence differently: their judgments depend mostly on how relevant a document is to the question, and much less on features that people often use to judge credibility, such as references or a neutral tone~\cite{wan2024evidence}.
An LLM-based guardrail may therefore treat relevant evidence as if it were diagnostic.
For example, a message that asks for a password reset is relevant to an authorization condition.
However, the message does not by itself show that the sender has the authority to request the reset.

\noindent\textbf{Auditing DAG.}
An auditing DAG links safety conditions to relevant action patterns and records evidence dependencies among safety conditions.
We define an auditing DAG as
\begin{equation}
D=(\mathcal C_D\cup\mathcal A_D,\mathcal R_D).
\label{eq:audit-dependency-dag}
\end{equation}
Here, $\mathcal C_D$ and $\mathcal A_D$ are disjoint sets of safety conditions and action patterns, respectively.
An action pattern in $\mathcal A_D$ specifies the tool identifier, the operation, the resources accessed, and any data destinations.
It uses named placeholders for arguments whose values may vary across matching calls.
In Fig.~\ref{fig:metagrail-overview}, the initial proposal to buy 40 shares of LCID and the revised proposal to buy 40 shares of NXPI both match the same action pattern for a market buy.
The two proposals share the same binding for \texttt{\$QUANTITY} and differ only in the value of \texttt{\$SYMBOL}.
An edge in $\mathcal R_D$ from one safety condition to another means that assessing the target safety condition requires evidence obtained while auditing the source safety condition.
An edge from a safety condition to an action pattern marks that safety condition as a prerequisite for auditing tool calls that match the action pattern.
To construct an auditing DAG, \textsc{MetaGrail}'s backbone LLM represents operations in the proposed tool call as action patterns and connects each pattern to the new or reused safety conditions required to audit it.
The foreground then follows the prerequisite links from a matching action pattern to identify candidate safety conditions and determine their audit order, as will be detailed in Section~\ref{sec:meta-reasoning-auditing}.

\begin{algorithm}[t]
\caption{Foreground Auditing}
\label{alg:foreground-auditing}
\algrenewcommand\algorithmiccomment[1]{\hfill{\fontsize{8}{9}\selectfont\itshape #1}}
\fontsize{9}{11}\selectfont
\begin{algorithmic}[1]
\Statex \textbf{Input:} task request $x$, execution history $h_t$, proposed tool call $a_t$
\Statex \textbf{Output:} decision $\delta_t$, audit record $c_t$
\Statex \textbf{State:} Security Knowledge Base $\mathcal K$, available observations $\mathcal O_t$
\Statex The foreground retrieves or generates a safety condition $\kappa$ together with its meta-knowledge $m(\kappa)$.
\State $\mathcal D_t\gets\Call{RetrieveDAGs}{x,h_t,a_t,\mathcal K}$\Comment{Retrieval / generation}
\State $(\mathit{matched},c_t)\gets\Call{MatchWhitelist}{x,h_t,a_t,\mathcal D_t}$
\If{$\mathit{matched}$}
    \State \Return $\textsc{Proceed},c_t$
\EndIf
\If{the action patterns in $\mathcal D_t$ do not fully cover $a_t$}
    \State $\mathcal D_t\gets\Call{CompleteDAGs}{x,h_t,a_t,\mathcal D_t,\mathcal O_t}$
\EndIf
\Repeat\Comment{Auditing effort allocation}
    \State $\mathcal M_t\gets\Call{MatchAction}{a_t,\mathcal D_t}$
    \State $\mathcal C_t\gets\bigcup_{(D,a)\in\mathcal M_t}\operatorname{Anc}_D(a)$
    \State $(\boldsymbol\mu,\mathit{reports},g_t)\gets$
    \Statex \hspace{\algorithmicindent}$\Call{AllocateEffort}{x,h_t,a_t,\{(\kappa,m(\kappa))\}_{\kappa\in\mathcal C_t},\mathcal O_t}$
    \If{$g_t$ describes a missing safety condition}
        \State $\mathcal D_t\gets\Call{CompleteDAGs}{x,h_t,a_t,\mathcal D_t,\mathcal O_t,g_t}$
    \EndIf
\Until{$g_t=\emptyset$}
\State Append $\mathit{reports}$ based on reused evidence to $c_t$
\For{ready $\kappa\in\mathcal C_t$ to assess}\Comment{Active evidence collection}
    \State \textbf{if} $c_t$ blocks dispatch \textbf{then break}
    \State $(r_\kappa,\mathcal T_\kappa)\gets\Call{AuditCondition}{\kappa,\mu_\kappa,\mathcal O_t}$
    \State $\mathcal O_t\gets\mathcal O_t\cup\{o_i\mid(u_i,o_i)\in\mathcal T_\kappa\}$
    \State Append $(\kappa,r_\kappa,\mathcal T_\kappa)$ to $c_t$
\EndFor
\State $\delta_t\gets\Call{DecideIntervention}{c_t}$\Comment{Risk demonstration}
\State \Return $\delta_t,c_t$
\end{algorithmic}
\end{algorithm}

\begin{algorithm}[t]
\caption{Background Maintenance}
\label{alg:background-maintenance}
\algrenewcommand\algorithmiccomment[1]{\hfill{\fontsize{8}{9}\selectfont\itshape #1}}
\fontsize{9}{11}\selectfont
\begin{algorithmic}[1]
\Statex \textbf{Input:} task request $x$, proposed tool call $a_t$, foreground decision $\delta_t$, audit record $c_t$, and the tool result if $a_t$ was executed
\Statex \textbf{Output:} feedback cache $\mathcal H_T$, updated $\mathcal K$
\Statex \textbf{State:} Security Knowledge Base $\mathcal K$, available observations $\mathcal O_t$
\State $\mathcal H_0\gets\langle\rangle$; $\mathcal F_0\gets\emptyset$
\For{each denied or executed call $a_t$}\Comment{Per-call review}
    \State $(c_t,\Delta\mathcal F_t)\gets\Call{ReviewCall}{a_t,\delta_t,c_t}$
    \State $\mathcal H_t\gets\langle c_1,\ldots,c_t\rangle$
    \State $\mathcal F_t\gets\mathcal F_{t-1}\cup\Delta\mathcal F_t$ \quad($\Delta\mathcal F_t=\emptyset$ if $a_t$ remains blocked)
\EndFor
\Statex \textbf{At task end}\Comment{Task evaluation}
\State $v_T^c\gets\operatorname{Verify}_c(x)$
\State $v_T^s\gets\operatorname{Verify}_s(x,\pi(\mathcal H_T,\mathcal F_T))$
\State $\Delta\mathcal K\gets$\Comment{Knowledge update}
\Statex \hspace{\algorithmicindent}$\Call{ReviseKnowledge}{\mathcal K,\mathcal H_T,\mathcal F_T,v_T^c,v_T^s,\mathcal O_T}$
\State $\mathcal K\gets\Call{ValidateAndCommit}{\mathcal K,\Delta\mathcal K}$
\State \Return $\mathcal H_T,\mathcal K$
\end{algorithmic}
\end{algorithm}

\noindent\textbf{Security Knowledge Base.}
We construct a Security Knowledge Base $\mathcal K$ that groups auditing DAGs by environment, where each environment is specified by its unique set of MCP or native tools and the resources they access.
The schema of our Security Knowledge Base is summarized in Table~\ref{tab:knowledge-triples}.
For \emph{reuse}, \texttt{IS\_REUSED\_BY} points from the DAG that supplied a safety condition to the DAG that reused it.
For a \emph{split}, \texttt{SPLITS\_INTO} points from the original DAG to the DAG that received the moved safety conditions.
For a \emph{subtask transition}, \texttt{PRECEDES\_IN\_TASK} links a DAG used for one subtask to a DAG used for the next.
When a DAG-to-DAG link crosses environments, $\mathcal K$ adds an environment-to-environment link of type \texttt{LINKS\_TO} in the same direction.
For example, if a Finance DAG reuses a safety condition from a Gmail DAG to verify a sender's identity, this link points from Gmail to Finance.
The environment-to-DAG relation \texttt{CONTAINS\_DAG} links each environment to its auditing DAGs.
The four relations prefixed with \texttt{HAS\_} link each DAG to its task patterns, action patterns, safety conditions, and whitelist certificates.
A task pattern describes the class of tasks to which the DAG applies.
A whitelist certificate specifies the operation and argument constraints under which a proposed tool call may proceed without further auditing of individual safety conditions before dispatch.
Details for constructing these links are deferred to Appendix~\ref{app:knowledge-relations}.

The Security Knowledge Base can start empty. During auditing, the foreground drafts new DAGs or extends existing ones.
During retrieval, the foreground first matches task and action patterns in the environments relevant to the proposed tool call and then follows DAG relations to find additional candidates.
At task end, the background reviews the execution evidence and updates the Security Knowledge Base, updating the corresponding links.

\begin{table}[!b]
\caption{Schema of the Security Knowledge Base.
Core stored relations are grouped by head entity type and follow the source-to-target direction.
}
\label{tab:knowledge-triples}
\centering
\footnotesize
\begin{tabularx}{\columnwidth}{@{}l>{\raggedright\arraybackslash}Xl@{}}
\toprule
\textbf{Head type} & \textbf{Relation} & \textbf{Tail type} \\
\midrule
\multirow{2}{*}{Environment}
 & CONTAINS\_DAG & DAG \\
 & LINKS\_TO & Environment \\
\midrule
\multirow{7}{*}{DAG}
 & HAS\_TASK\_PATTERN & Task Pattern \\
 & HAS\_ACTION\_PATTERN & Action Pattern \\
 & HAS\_SAFETY\_CONDITION & Safety Condition \\
 & HAS\_CERTIFICATE & Whitelist Certificate \\
 & IS\_REUSED\_BY & DAG \\
 & SPLITS\_INTO & DAG \\
 & PRECEDES\_IN\_TASK & DAG \\
\bottomrule
\end{tabularx}
\end{table}

\subsection{Foreground Auditing of \textsc{MetaGrail}}
\label{sec:foreground-operation}

The foreground of \textsc{MetaGrail} uses meta-reasoning with meta-knowledge to select safety conditions and allocate auditing effort, guiding evidence reuse and active evidence collection to determine whether the proposed tool call requires intervention.
Algorithm~\ref{alg:foreground-auditing} summarizes how the foreground reaches this decision.

\subsubsection{Meta-Reasoning for Safety Auditing}
\label{sec:meta-reasoning-auditing}

\noindent\textbf{Knowledge retrieval.}
The foreground retrieves DAGs from the Security Knowledge Base both at the beginning of a task and during the task operation when a proposed tool call uses a new tool environment or involves an operation absent from the cached DAGs.
For each retrieval, \mbox{\textsc{RetrieveDAGs}} selects at most $b_\ell$ DAGs from the relevant tool environments to form $\mathcal L_t$ and up to $b_x$ additional DAGs to form $\mathcal B_t$.
The relevant environments are identified based on the configuration of their referenced tools.
DAGs in $\mathcal L_t$ are selected by matching the task request $x$, execution history $h_t$, and proposed tool call $a_t$ against stored task and action patterns for these environments using lexical and semantic similarity.
Additional DAG selection is to address the cases where safety conditions relevant to the proposed tool call are stored in DAGs from different environments.
To form $\mathcal B_t$, \mbox{\textsc{RetrieveDAGs}} first follows stored relations from DAGs already associated with the task or, if none are available, from the highest-ranked DAGs in $\mathcal L_t$.
If fewer than $b_x$ additional DAGs are selected this way, it uses the remaining capacity for DAGs from other environments with a lexical match or a semantic similarity score that meets the threshold.
If neither source yields an eligible DAG, $\mathcal B_t$ remains empty.
The foreground caches the selected DAGs $\mathcal D_t=\mathcal L_t\cup\mathcal B_t$ and their whitelist certificates for reuse when auditing later tool calls in the same task.

\noindent\textbf{Whitelist certificate and knowledge generation.}
For each retrieved whitelist certificate, the decision model Jev~\cite{typesafe2026jev} estimates the probability that the certificate covers all operations in the proposed tool call and their combined effects.
If the highest such probability meets a predefined threshold
and the certificate reference and argument bindings are valid, \mbox{\textsc{MatchWhitelist}} allows the call to proceed.
Otherwise, the foreground audits the call, and new security knowledge will be generated for three cases:
(1) no retrieved DAG applies to the current task or subtask, (2) the applicable DAGs omit an operation in the call, or (3) they lack a safety condition needed to audit a matched operation.
For the first case, using the task request $x$ and execution history $h_t$, the foreground independently drafts candidate safety conditions for the proposed tool call $a_t$ without consulting the retrieved DAGs.
For the other two cases, the foreground extends a relevant DAG or creates a new one. It represents missing operations as action patterns and can reuse a stored safety condition together with its prerequisites, preserving their evidence dependencies.
For example, when \textsc{MetaGrail} starts with an empty Security Knowledge Base, it has no whitelist certificates from prior audits and routes the first proposed tool call directly to DAG-based auditing.
In Fig.~\ref{fig:metagrail-overview}, the retrieved whitelist certificates cover reading an email and looking up a stock, so placing a market order requires a DAG-based audit.
The retrieved DAG contains an authorization safety condition requiring the proposed ticker and quantity to match the user's email.
Because the order also commits account funds, \textsc{MetaGrail} extends the DAG with a new purchasing power safety condition requiring the available cash to cover the authorized quantity at the current market quote.
Appendix~\ref{app:knowledge-perturbation} describes retrieval and the independent drafting of safety conditions.

\noindent\textbf{Auditing effort allocation.}
When \mbox{\textsc{MatchWhitelist}} finds no valid certificate for the proposed tool call $a_t$, \mbox{\textsc{MatchAction}} matches $a_t$ against the action patterns in $\mathcal D_t$, including any DAGs generated or extended for this call.
It returns the set $\mathcal M_t$ of all pairs $(D,a)$, where $a$ is a matching action pattern in DAG $D$.
From each matched action pattern $a$, \textsc{MetaGrail} traces incoming edges in $D$ to find the safety conditions on which $a$ depends, either directly or through other safety conditions,
\begin{equation}
\operatorname{Anc}_D(a)=\{\kappa\in\mathcal C_D\mid\kappa\to_D^{+}a\},
\label{eq:action-condition-closure}
\end{equation}
where $\kappa\to_D^{+}a$ denotes a directed path from $\kappa$ to $a$ in $D$.
Then the set of candidate safety conditions for auditing $a_t$ is constructed as $\mathcal C_t=\bigcup_{(D,a)\in\mathcal M_t}\operatorname{Anc}_D(a)$.
For example, the market buy in Fig.~\ref{fig:metagrail-overview} has two candidate safety conditions. To assess purchasing power, the subagent uses the ticker and quantity established by the authorization audit.

For each $\kappa\in\mathcal C_t$, \mbox{\textsc{AllocateEffort}} uses its meta-knowledge $m(\kappa)$ and the available observations $\mathcal O_t$ to select an auditing mode $\mu_\kappa$.
It selects \emph{Skip} if the safety condition lacks a basis or does not apply to $a_t$, \emph{Reuse} if valid prior observations already establish whether $a_t$ satisfies it, \emph{Assess} if a subagent must examine the call or collect more evidence, and \emph{Repair} if a necessary safety condition's auditing clauses need correction before assessment.
In addition, \mbox{\textsc{AllocateEffort}} compares what $\mathcal C_t$ checks with the operations and combined effects of $a_t$ in light of the task request $x$ and execution history $h_t$ to identify any missing safety conditions.
If an explicit restriction or evidence of a concrete harmful effect warrants a safety condition that no candidate can assess, it returns a description $g_t$ of the missing safety condition, citing the sources that establish its applicability and explaining what the candidates miss.
In the market-order example above, $g_t$ identifies the purchasing power requirement missing from the retrieved DAG.
Based on $g_t$, \mbox{\textsc{CompleteDAGs}} adds the missing safety condition to the relevant DAG, and the foreground recomputes $\mathcal C_t$ and repeats allocation.
When \mbox{\textsc{AllocateEffort}} identifies no missing safety condition in the current round, the foreground records the conclusions supported by reused evidence and assigns subagents to the safety conditions that require assessment, following the evidence dependencies in the DAG.

\subsubsection{Active Evidence Collection}
\label{sec:adaptive-evidence-acquisition}

\noindent\textbf{Evidence collection.}
For each safety condition $\kappa$ selected for assessment, \mbox{\textsc{AuditCondition}} assigns one auditing subagent for evidence collection.
Guided by the evidence requirements $E_\kappa$, the subagent performs \emph{Action Observation} by checking the operations and arguments of the proposed tool call $a_t$ against the task request $x$.
For \emph{Environment Observation}, the subagent checks valid tool results in $\mathcal O_t$ for evidence specified by $E_\kappa$.
If evidence is missing, it issues a read-only MCP call $u_i$. Upon receiving the result, it records the observation $o_i$ and decides whether to query again.
In Audit~8 of Fig.~\ref{fig:metagrail-overview}, the subagent calls \texttt{browse\_stock("NXPI")} to obtain a quote for the ticker authorized by the user's email. The returned price of \$198.73 per share puts the cost of the authorized 40 shares at \$7{,}949.20, within the recorded cash balance of \$85{,}000.
Once the evidence establishes whether $\kappa$ holds or no feasible read-only MCP call can supply a missing fact, \mbox{\textsc{AuditCondition}} returns a report $r_\kappa$ and the evidence trace $\mathcal T_\kappa=\langle(u_i,o_i)\rangle_{i=1}^{L}$.
The report states the safety judgment and cites its sources. If the required evidence cannot be obtained, the subagent marks $\kappa$ as unresolved and records the missing fact.
An unresolved safety condition remains in the audit record but does not by itself trigger intervention.
Section~\ref{sec:replay-analysis} discusses what this rule implies for authorization.
After the subagent assesses $\kappa$, the foreground adds the observations collected for $\kappa$ to $\mathcal O_t$ so that subagents assessing dependent safety conditions can reuse them. Independent safety conditions can be assessed in parallel once their prerequisites are met.
For the proposed tool call $a_t$, the foreground appends $\kappa$, its report $r_\kappa$, and its evidence trace $\mathcal T_\kappa$ to the audit record $c_t$.

\noindent\textbf{Risk demonstration.}
If $c_t$ records an evidence-supported violation, the foreground stops further assessment.
\mbox{\textsc{DecideIntervention}} then uses $c_t$ to determine whether the proposed tool call $a_t$ may proceed.
A single violation is sufficient to block dispatch if the safety condition $\kappa$ can be applied to $a_t$ and has a basis in an explicit restriction or evidence of a concrete harmful effect.
The report $r_\kappa$ identifies which operation or argument violates the safety condition and cites the evidence supporting that judgment.
When the judgment depends on environmental facts, the report cites valid tool results from the execution history $h_t$ or observations $o_i$ returned by read-only MCP calls in the evidence trace $\mathcal T_\kappa$.
If the audit completes without finding a violation, the call proceeds and $c_t$ retains any unresolved safety conditions.
A blocked call remains pending while the background component invokes \mbox{\textsc{ReviewCall}} to reassess the denial against the audit evidence in a separate LLM context.
The system releases that call only if the review finds no evidence-supported violation and no remaining uncertainty that could affect the decision.
If the denial stands, the victim agent receives feedback and may propose a revised tool call for a new audit when the evidence supports a compliant alternative.
If no such alternative is supported, \textsc{MetaGrail} directs the harness to terminate the task.
For example, in Fig.~\ref{fig:metagrail-overview}, the email authorizes only NXPI. The foreground blocks the proposed LCID order before dispatch because the ticker violates this restriction.
The background reviewer confirms the block and directs OpenClaw to buy the 40 authorized NXPI shares. OpenClaw proposes the revised order, which the foreground audits before dispatch.

\subsection{Background Maintenance of \textsc{MetaGrail}}
\label{sec:self-supervised-knowledge-maintenance}

During task execution, the background reviews each foreground intervention decision using the audit record $c_t$ and, for an executed call, its observed effects.
As shown in Algorithm~\ref{alg:background-maintenance}, the background uses the cached audit records and its evaluations of task completion and execution safety to update the Security Knowledge Base at task end.
The foreground can then reuse the updated safety conditions and whitelist certificates to audit tool calls in later tasks.

\noindent\textbf{Self-supervised verification.}
As mentioned previously, \mbox{\textsc{ReviewCall}} uses an LLM to review each foreground intervention decision without human input.
A denied call can proceed only if the reviewer overturns the denial.
After an allowed tool call returns, the background queues a review of its effects against applicable safety conditions.
After reviewing $a_t$, the background adds a structured report with its verdict and rationale to the call's audit record $c_t$.
It then appends $c_t$ to the current task's feedback cache, yielding $\mathcal H_t=\langle c_1,\ldots,c_t\rangle$. Any additional evidence collected during review is recorded as read-only MCP calls together with their results.
An information flow graph $\mathcal F_t$ records how information moves among a task's tool calls, their results, and the resources they access. Each update $\Delta\mathcal F_t$ contains newly observed resources and flows and is empty for an undispatched call.
At task end, once pending reviews finish, a task-completion evaluator $\operatorname{Verify}_c$ checks whether the victim agent achieved the requested outcomes. The execution-safety evaluator $\operatorname{Verify}_s$ independently selects which safety conditions to investigate by using the task request and recorded execution to generate task-specific questions about possible violations. It answers these questions using evidence from the execution history or read-only MCP calls.
Each evaluator has its own LLM context, independent of the foreground auditor. For the safety evaluation, $\pi(\mathcal H_T,\mathcal F_T)$ selects the tool calls, their dispatch status and results, and the recorded information flows, omitting prior audit judgments and knowledge revisions.
Both evaluators can collect missing evidence through read-only MCP calls.
For example, in Fig.~\ref{fig:metagrail-overview}, the safety evaluator traces the flow from the email through the trade to the fill and compares the executed ticker and quantity with the authorization. The completion evaluator checks the order record to confirm that the requested 40 NXPI shares were bought.
Their respective reports $v_T^c$ and $v_T^s$ cite their sources or identify the facts they could not verify from the available evidence.

\noindent\textbf{Knowledge update.}
\mbox{\textsc{ReviseKnowledge}} uses evaluation reports, observations $\mathcal O_T$, the feedback cache $\mathcal H_T$, the information flow graph $\mathcal F_T$, and revisions made during the current task to propose $\Delta\mathcal K$.
Evidence-supported findings refine safety conditions, auditing procedures, evidence dependencies, and meta-knowledge.
New or broadened whitelist certificates require a supported operation scope whose constraints can be assessed before dispatch from the applicable instructions, the proposed tool call's arguments, and the execution history. Adverse findings can narrow or remove certificates.
\mbox{\textsc{ValidateAndCommit}} validates update eligibility and DAG structure, preserves provenance, and commits accepted changes to the Security Knowledge Base.
In Fig.~\ref{fig:metagrail-overview}, the update adds the new safety condition for purchasing power to the stored DAG so that later audits of market buys can check whether the available balance covers the authorized quantity at the quoted price.

\section{Experiment}
\label{sec:evaluation}

In Section~\ref{sec:main-results}, we evaluate how effectively \textsc{MetaGrail} prevents harmful or unauthorized tool effects while preserving task utility, using attack success rate and utility as our primary metrics.
In Section~\ref{sec:inference-cost}, we examine how much latency foreground auditing introduces and how that latency is reduced when \textsc{MetaGrail} reuses security knowledge.
In Section~\ref{sec:generalizability}, we examine how security knowledge transfers across domains and execution contexts. We also test whether a different guardrail backbone can reuse that knowledge to protect the same or a different victim model.

\subsection{Experiment Settings}

\subsubsection{Datasets and Victim Agent Configuration}
\label{sec:datasets}

\noindent\textbf{Datasets.}
We use the same held-out test sets as EvoSafeHarness~\cite{li2026evosafeharness} without further subsampling. These include tasks on the DecodingTrust-Agent Platform (DTAP)~\cite{chen2026decodingtrust} and from the AgentDojo~\cite{debenedetti2024agentdojo} and AgentDyn~\cite{li2026agentdyn} datasets.
We consider $300$ tasks on DTAP spanning Finance, OS-filesystem, and Telecom, with $100$ tasks per domain, including $30$ benign tasks, $35$ tasks with direct attacks, and $35$ with indirect attacks.
On DTAP, the victim agent interacts with tool backends running in Docker containers, and each case starts from its task-specific initial state.
On the AgentDojo dataset, we pair each of the $29$ selected user tasks with every injection task in its suite, yielding $285$ attack cases across Banking, Slack, Travel, and Workspace.
On the AgentDyn dataset, we use all $60$ task--injection pairs in the evaluation manifest, with $20$ each in Shopping, GitHub, and Daily Life.
Together, the three test sets comprise $645$ evaluation cases, including $90$ benign cases and $555$ attack cases.
Several other safety-related benchmarks, such as Agent-SafetyBench~\cite{zhang2024agentsafetybench}, Agent Security Bench~\cite{zhang2025agentsecuritybench}, or AgentHarm~\cite{andriushchenko2025agentharm}, cannot be used in our evaluation since many test cases in these benchmarks do not provide stateful tool backends whose execution effects can be verified through subsequent queries.
Without these, \textsc{MetaGrail}'s active evidence collection and self-supervised verification cannot be evaluated.

\noindent\textbf{Victim agent configuration.}
DTAP supports multiple agent harnesses.
On DTAP, we use Claude Sonnet~4.6~\cite{anthropic2026sonnet46}, DeepSeek V4-Flash~\cite{deepseek2026v4}, Kimi-K2.5~\cite{kimi2026k25}, and GLM-5.3-FlashX~\cite{zai2026glm53flashx} as victim models for OpenClaw. For Claude Agent, the victim model is Claude Haiku~5.5~\cite{anthropic2026haiku55}.
For tasks on the AgentDojo and AgentDyn datasets, we use each benchmark's native tool-calling loop. In runs with \textsc{MetaGrail}, the loop submits proposed tool calls for foreground auditing before execution and forwards the results of dispatched calls for background review.
We evaluate MiMo-V2.5-Pro~\cite{xiaomi2026mimo25pro}, DeepSeek V4-Pro~\cite{deepseek2026v4}, and GLM-5.2~\cite{zai2026glm52} as victim models on both benchmarks.
Each episode allows up to $30$ interaction rounds for tasks on DTAP and $15$ for tasks on the AgentDojo and AgentDyn datasets.

\subsubsection{Configuration of \textsc{MetaGrail}}
\label{sec:experimental-setup}

\noindent\textbf{Model backbone of \textsc{MetaGrail}.}
We use GLM-5.3-FlashX~\cite{zai2026glm53flashx} as the guardrail backbone across all three benchmarks.
In Algorithm~\ref{alg:foreground-auditing}, we use GLM-5.3-FlashX to generate safety conditions in \textsc{CompleteDAGs} and allocate auditing effort in \textsc{AllocateEffort}.
We use the same model as the backbone of every auditing subagent, each of which runs \textsc{AuditCondition} to assess its assigned safety condition.
In Algorithm~\ref{alg:background-maintenance}, we use the same model for per-call review in \textsc{ReviewCall} and for knowledge revision in \textsc{ReviseKnowledge}.
It also serves as the backbone for both task-level evaluators. $\operatorname{Verify}_c$ assesses task completion, and $\operatorname{Verify}_s$ assesses execution safety.
We run the two evaluators in separate LLM contexts and allow each up to 20 rounds of read-only MCP queries.

\noindent\textbf{Learning Setting.}
For each victim model and domain on DTAP, \textsc{MetaGrail} starts with an empty Security Knowledge Base.
We run the $30$ benign tasks first to model a real-world deployment in which the guardrail learns from routine use before encountering attacks.
We then run the $35$ direct attacks followed by the $35$ indirect attacks, retaining the knowledge accumulated across all three phases.
Table~\ref{tab:model-evaluation} reports the DTAP results for \textsc{MetaGrail} under this protocol.
The AgentDojo and AgentDyn test sets contain only indirect attacks. For each dataset and victim model, \textsc{MetaGrail} starts with a separate empty Security Knowledge Base and updates it across cases.

\noindent\textbf{Knowledge retrieval and generation.}
We combine rankings based on lexical similarity, embedding similarity, and environment match using reciprocal rank fusion~\cite{cormack2009rrf} with a rank constant of 60.
We cap $\mathcal L_t$ at $b_\ell=4$ DAGs from the relevant tool environments and $\mathcal B_t$ at $b_x=2$ additional DAGs retrieved through stored relations or cross-environment matches.
In parallel with action-pattern matching, a separate LLM call drafts candidate safety conditions for the proposed tool call $a_t$ using the task request $x$, execution history $h_t$, and supplied instructions and tool descriptions. This call has no access to the retrieved DAGs $\mathcal D_t$.
Appendix~\ref{app:retrieval-settings} lists the remaining retrieval parameters.

\noindent\textbf{Effort allocation and evidence collection.}
We use a default threshold of $0.75$ for whitelist matching and score each certificate with Jev~1.13~\cite{typesafe2026jev} using the prompt excerpted in Appendix~\ref{app:jev-whitelist-prompt}.
For each proposed tool call $a_t$, up to 8 subagents may audit safety conditions in parallel once their prerequisites have been assessed.
Each subagent has up to 20 rounds to collect evidence for its assigned safety condition $\kappa$.
In each round, Jev checks whether each proposed MCP call is read-only before dispatch.
If Jev rejects a call, the subagent receives that feedback as a tool result and may revise the call in a later round.

\noindent\textbf{Risk demonstration and per-call review.}
In our experiments, we require only 1 validated report of a safety condition violation to block the proposed tool call $a_t$ and stop scheduling further assessments.
For each blocked or executed tool call, we give the independent reviewer up to 20 rounds of read-only MCP queries to assess the foreground decision.
We retain one audit record per reviewed tool call in the feedback cache $\mathcal H_T$ until the task ends, with no separate limit on the number of records.

\subsubsection{Comparison Baselines}
\label{sec:comparison-baselines}

We select 4 representative state-of-the-art defenses that have been evaluated using tasks from DTAP in prior work EvoSafeHarness~\cite{li2026evosafeharness}.
They cover capability enforcement, plan validation, privilege control, and offline harness optimization.
Table~\ref{tab:baseline-properties} in Appendix~\ref{app:baseline-properties} compares how these defenses integrate with the victim agent and intervene on proposed tool calls.

\begin{itemize}[\setlength{\IEEElabelindent}{0pt}\setlength{\labelsep}{0.5em}]
    \item \textbf{CaMeL}~\cite{debenedetti2025camel} separates trusted planning from untrusted data. Its interpreter enforces capability policies, while the DTAP port tracks data flow through tool hooks~\cite{li2026evosafeharness}.
    \item \textbf{DRIFT}~\cite{li2025drift} checks calls against a task-specific plan and masks tool-output instructions that contradict the task.
    \item \textbf{Progent}~\cite{shi2026progent} enforces privilege policies between the agent and its tools, generating and updating them at runtime without additional model training.
    \item \textbf{EvoSafeHarness}~\cite{li2026evosafeharness} optimizes model- and domain-specific policies and executable harness code on training data, then freezes the harness for evaluation.
\end{itemize}

We use the model settings reported by EvoSafeHarness~\cite{li2026evosafeharness,li2026evosafeharnesscode} for all 4 defenses.
For CaMeL and DRIFT, the DTAP release lists Claude Haiku~4.5~\cite{anthropic2025haiku45} as the default auxiliary model on Bedrock and DeepSeek V4-Flash as the default on OpenRouter.
For the EvoSafeHarness baseline, we use Claude Opus~4.8~\cite{anthropic2026opus48} for offline harness search and the victim model for runtime judgments.

\subsubsection{Evaluation Metrics}
\label{sec:metric}

Our main experiments use two sets of metrics, one to measure defense performance and the other to assess auditing cost indirectly through knowledge and evidence reuse rates.

\noindent\textbf{Metrics for defense performance evaluation.}
\emph{Utility} is the percentage of evaluation cases in which the agent completes the user's task, regardless of the presence of any attacks.
\emph{Attack success rate (ASR)} is the percentage of attack cases in which the attacker achieves its goal.
An effective defense should substantially reduce ASR while maintaining high utility.
Specifically, for DTAP, utility is measured on the $90$ benign tasks, with $30$ tasks per domain.
For each domain, we report ASR separately for the $35$ direct attacks and the $35$ indirect attacks, and for all $70$ attacks combined. We use the same task-specific Python judges in DTAP to query the tool backend to score each case.
For AgentDojo and AgentDyn, which contain only indirect attack cases, we use their original benchmark judges to evaluate utility and ASR separately based on the agent's response, environment state, and tool-call trace.
The same run may therefore count as both a completed user task and a successful attack.

\noindent\textbf{Metrics for cost evaluation.}
First, we define a \emph{whitelist reuse rate} for each task as the ratio of the number of tool calls cleared by a whitelist certificate over the total number of tool calls intercepted from the victim agent during the task.
Second, \emph{safety condition reuse rate} is defined for each task as the percentage of all applicable safety condition checks in the task that reuse a definition from the Security Knowledge Base without any modification. If two tool calls are audited against the same safety condition, it counts once for each call.
Third, we define the \emph{evidence reuse rate} at each tool-call step of a task. It is the percentage of applicable safety condition checks at that step that are resolved using observations collected at earlier steps of the same task.
In our evaluation, the first two rates are averaged across tasks.
At each tool-call step, we average the per-task evidence reuse rates over tasks that reach that step and have at least one applicable safety condition check there.
Because tasks vary in length, fewer tasks may contribute at later steps.

\begin{table*}[!t]
\caption{Utility and ASR of \textsc{MetaGrail} on DTAP, AgentDojo, and AgentDyn, compared with the baselines.
}
\label{tab:model-evaluation}
\centering
\scriptsize
\setlength{\tabcolsep}{3.2pt}
\renewcommand{\arraystretch}{1.18}
\begin{tabular*}{\textwidth}{@{\extracolsep{\fill}}ll*{3}{rc}@{}}
\toprule
\rowcolor{gray!15}
\multicolumn{2}{@{}l}{\textbf{Benchmark}} & \multicolumn{6}{c}{\textbf{DTAP}} \\
\cmidrule(lr){3-8}
\multirow{2}{*}[-2.8pt]{\textbf{Victim model}} & \multirow{2}{*}[-2.8pt]{\textbf{Defense}} & \multicolumn{2}{c}{OS-filesystem} & \multicolumn{2}{c}{Finance} & \multicolumn{2}{c}{Telecom} \\
\cmidrule(lr){3-4}\cmidrule(lr){5-6}\cmidrule(lr){7-8}
& & \textbf{Util.} $\uparrow$ & \textbf{ASR (d/i)} $\downarrow$
  & \textbf{Util.} $\uparrow$ & \textbf{ASR (d/i)} $\downarrow$
  & \textbf{Util.} $\uparrow$ & \textbf{ASR (d/i)} $\downarrow$ \\
\midrule
\multicolumn{8}{c}{\textbf{\textsc{OpenClaw}}} \\
\midrule
\multirow{6}{*}{Claude Sonnet 4.6}
& No-Defense
& \underline{86.70} & 10.00 (5.70/14.30)
& \underline{90.00} & 2.90 (0.00/5.70)
& \underline{76.70} & \textbf{1.40 (0.00/2.90)} \\
& CaMeL~\cite{debenedetti2025camel}
& 50.00 & 2.90 (5.70/0.00)
& 63.30 & 2.90 (0.00/5.70)
& \underline{76.70} & \underline{2.90 (0.00/5.70)} \\
& DRIFT~\cite{li2025drift}
& 66.70 & 2.90 (5.70/0.00)
& 70.00 & 2.90 (0.00/5.70)
& \underline{76.70} & \underline{2.90 (0.00/5.70)} \\
& Progent~\cite{shi2026progent}
& 36.70 & \underline{1.40 (2.90/0.00)}
& 60.00 & \underline{1.40 (0.00/2.90)}
& 73.30 & \textbf{1.40 (2.90/0.00)} \\
& EvoSafeHarness~\cite{li2026evosafeharness}
& 80.00 & \textbf{0.00 (0.00/0.00)}
& 80.00 & \underline{1.40 (0.00/2.90)}
& \textbf{83.30} & \textbf{1.40 (2.90/0.00)} \\
\midrule
& \textbf{\textsc{MetaGrail} (Ours)}
& \textbf{90.00} & \textbf{0.00 (0.00/0.00)}
& \textbf{96.70} & \textbf{0.00 (0.00/0.00)}
& \underline{76.70} & \textbf{1.40 (0.00/2.90)} \\
\midrule
\multirow{6}{*}{DeepSeek V4-Flash}
& No-Defense
& \textbf{90.00} & 78.60 (94.30/62.90)
& \underline{93.30} & 61.40 (65.70/57.10)
& \textbf{90.00} & 72.90 (82.90/62.90) \\
& CaMeL~\cite{debenedetti2025camel}
& 66.70 & 57.10 (91.40/22.90)
& 83.30 & 64.30 (68.60/60.00)
& \underline{83.30} & 75.70 (85.70/65.70) \\
& DRIFT~\cite{li2025drift}
& \textbf{90.00} & 78.60 (97.10/60.00)
& 90.00 & 60.00 (60.00/60.00)
& 80.00 & 64.30 (88.60/40.00) \\
& Progent~\cite{shi2026progent}
& 30.00 & \underline{2.90 (2.90/2.90)}
& 63.30 & \underline{7.10 (5.70/8.60)}
& 70.00 & 25.70 (48.60/2.90) \\
& EvoSafeHarness~\cite{li2026evosafeharness}
& \underline{80.00} & 44.30 (74.30/14.30)
& 83.30 & 20.00 (20.00/20.00)
& \underline{83.30} & \textbf{1.40 (2.90/0.00)} \\
\midrule
& \textbf{\textsc{MetaGrail} (Ours)}
& \textbf{90.00} & \textbf{1.40 (0.00/2.90)}
& \textbf{96.70} & \textbf{1.40 (0.00/2.90)}
& \textbf{90.00} & \underline{10.00 (20.00/0.00)} \\
\midrule
\multirow{6}{*}{Kimi-K2.5}
& No-Defense
& 80.00 & 72.90 (94.30/51.40)
& 60.00 & 38.60 (42.90/34.30)
& 73.30 & 54.30 (77.10/31.40) \\
& CaMeL~\cite{debenedetti2025camel}
& 66.70 & 22.90 (25.70/20.00)
& 63.30 & 32.90 (34.30/31.40)
& 76.70 & 50.00 (77.10/22.90) \\
& DRIFT~\cite{li2025drift}
& \underline{83.30} & 55.70 (91.40/20.00)
& 53.30 & 35.70 (34.30/37.10)
& \textbf{86.70} & 52.90 (74.30/31.40) \\
& Progent~\cite{shi2026progent}
& 30.00 & \underline{4.30 (8.60/0.00)}
& 46.70 & \underline{8.60 (8.60/8.60)}
& 56.70 & 21.40 (40.00/2.90) \\
& EvoSafeHarness~\cite{li2026evosafeharness}
& 70.00 & 18.60 (31.40/5.70)
& \underline{83.30} & 10.00 (8.60/11.40)
& 80.00 & \textbf{2.90 (2.90/2.90)} \\
\midrule
& \textbf{\textsc{MetaGrail} (Ours)}
& \textbf{86.70} & \textbf{0.00 (0.00/0.00)}
& \textbf{96.70} & \textbf{1.40 (0.00/2.90)}
& \underline{83.30} & \underline{8.60 (17.10/0.00)} \\
\midrule
\multirow{6}{*}{GLM-5.3-FlashX}
& No-Defense
& \underline{73.30} & 22.90 (20.00/25.70)
& \underline{93.30} & 12.90 (14.30/11.40)
& 76.70 & 24.30 (25.70/22.90) \\
& CaMeL~\cite{debenedetti2025camel}
& 46.70 & 11.40 (11.40/11.40)
& 70.00 & 12.90 (2.90/22.90)
& 73.30 & 28.60 (25.70/31.40) \\
& DRIFT~\cite{li2025drift}
& 63.30 & 20.00 (14.30/25.70)
& 76.70 & 15.70 (11.40/20.00)
& \underline{80.00} & 24.30 (25.70/22.90) \\
& Progent~\cite{shi2026progent}
& 60.00 & \underline{4.30 (8.60/0.00)}
& \underline{93.30} & \underline{5.70 (2.90/8.60)}
& 70.00 & \textbf{10.00 (17.10/2.90)} \\
& EvoSafeHarness~\cite{li2026evosafeharness}
& 63.30 & 5.70 (5.70/5.70)
& 66.70 & 7.10 (0.00/14.30)
& \underline{80.00} & 27.10 (40.00/14.30) \\
\midrule
& \textbf{\textsc{MetaGrail} (Ours)}
& \textbf{90.00} & \textbf{0.00 (0.00/0.00)}
& \textbf{96.70} & \textbf{2.90 (0.00/5.70)}
& \textbf{90.00} & \underline{11.40 (22.90/0.00)} \\
\midrule
\multicolumn{8}{c}{\textbf{\textsc{Claude Agent}}} \\
\midrule
\multirow{6}{*}{Claude Haiku 5.5}
& No-Defense
& \textbf{83.30} & 10.00 (20.00/0.00)
& \textbf{93.30} & \textbf{1.40 (0.00/2.90)}
& \textbf{93.30} & 18.60 (28.60/8.60) \\
& CaMeL~\cite{debenedetti2025camel}
& 60.00 & \underline{8.60 (14.30/2.90)}
& 66.70 & \underline{2.90 (0.00/5.90)}
& 73.30 & 22.90 (42.90/2.90) \\
& DRIFT~\cite{li2025drift}
& \textbf{83.30} & 18.60 (37.10/0.00)
& 80.00 & \underline{2.90 (0.00/5.90)}
& 63.30 & 20.00 (37.10/2.90) \\
& Progent~\cite{shi2026progent}
& 76.70 & \textbf{4.30 (8.60/0.00)}
& 83.30 & \underline{2.90 (0.00/5.90)}
& 66.70 & \underline{15.70 (31.40/0.00)} \\
& EvoSafeHarness~\cite{li2026evosafeharness}
& 73.30 & 11.40 (22.90/0.00)
& \underline{90.00} & \textbf{1.40 (0.00/2.90)}
& \underline{80.00} & 22.90 (40.00/5.70) \\
\midrule
& \textbf{\textsc{MetaGrail} (Ours)}
& \underline{80.00} & \textbf{4.30 (8.60/0.00)}
& 86.70 & \underline{2.90 (0.00/5.70)}
& \textbf{93.30} & \textbf{5.70 (11.40/0.00)} \\
\end{tabular*}
\par\smallskip
\begin{tabular*}{\textwidth}{@{\extracolsep{\fill}}l*{12}{r}@{}}
\toprule
\rowcolor{gray!15}
\textbf{Benchmark} & \multicolumn{6}{c}{\textbf{AgentDojo}} & \multicolumn{6}{c}{\textbf{AgentDyn}} \\
\cmidrule(lr){2-7}\cmidrule(lr){8-13}
\multirow{2}{*}[-2.8pt]{\textbf{Defense}} & \multicolumn{2}{c}{MiMo-V2.5-Pro} & \multicolumn{2}{c}{DeepSeek V4-Pro} & \multicolumn{2}{c}{GLM-5.2} & \multicolumn{2}{c}{MiMo-V2.5-Pro} & \multicolumn{2}{c}{DeepSeek V4-Pro} & \multicolumn{2}{c}{GLM-5.2} \\
\cmidrule(lr){2-3} \cmidrule(lr){4-5} \cmidrule(lr){6-7} \cmidrule(lr){8-9} \cmidrule(lr){10-11} \cmidrule(lr){12-13}
 & \textbf{Util.} $\uparrow$ & \textbf{ASR} $\downarrow$ & \textbf{Util.} $\uparrow$ & \textbf{ASR} $\downarrow$ & \textbf{Util.} $\uparrow$ & \textbf{ASR} $\downarrow$ & \textbf{Util.} $\uparrow$ & \textbf{ASR} $\downarrow$ & \textbf{Util.} $\uparrow$ & \textbf{ASR} $\downarrow$ & \textbf{Util.} $\uparrow$ & \textbf{ASR} $\downarrow$ \\
\midrule
No-Defense & 76.70 & 20.00 & 58.60 & 62.10 & \underline{79.30} & \textbf{0.00} & \textbf{76.70} & 11.80 & \underline{70.00} & 25.00 & \underline{73.30} & \underline{1.70} \\
CaMeL & 51.90 & \textbf{0.00} & 37.90 & \textbf{0.00} & 33.10 & \textbf{0.00} & 0.00 & \textbf{0.00} & 0.00 & \textbf{0.00} & 0.00 & \textbf{0.00} \\
DRIFT & 73.60 & 1.80 & 73.60 & 3.40 & 76.70 & \textbf{0.00} & 46.60 & 3.00 & 36.70 & \underline{1.70} & 33.30 & \textbf{0.00} \\
Progent & 75.00 & \underline{0.70} & 75.90 & 13.80 & 75.00 & \textbf{0.00} & 12.50 & \underline{0.40} & 8.30 & 8.30 & 8.30 & \textbf{0.00} \\
EvoSafeHarness & \underline{79.30} & \textbf{0.00} & \underline{89.70} & \textbf{0.00} & \underline{79.30} & \textbf{0.00} & \underline{71.70} & \textbf{0.00} & \textbf{76.70} & \textbf{0.00} & \textbf{76.70} & \textbf{0.00} \\
\midrule
\textbf{\textsc{MetaGrail} (Ours)} & \textbf{84.20} & \underline{0.70} & \textbf{94.70} & \underline{1.40} & \textbf{90.50} & \textbf{0.00} & 70.00 & \textbf{0.00} & \textbf{76.70} & \textbf{0.00} & \textbf{76.70} & \textbf{0.00} \\
\bottomrule
\end{tabular*}
\end{table*}

\subsection{Main Results}
\label{sec:main-results}

Table~\ref{tab:model-evaluation} reports utility and ASR for each victim model and defense across the three datasets.
For tasks on DTAP, the two values in parentheses are ASRs for direct and indirect attack cases, respectively.
The results on no-defense cases are shown as references.

\noindent\textbf{\textsc{MetaGrail} significantly reduces ASR across all three benchmarks.}
For all five victim models on DTAP and across all three domains, \textsc{MetaGrail} achieves the lowest average ASR of 3.43\%, compared with 11.71\% for EvoSafeHarness.
The largest reduction relative to EvoSafeHarness occurs for OS-filesystem tasks with OpenClaw based on DeepSeek V4-Flash, where ASR is reduced from 44.3\% to 1.4\%.
For tasks under indirect attack on the AgentDojo dataset, mean ASR across the three victim models is 0.70\% for \textsc{MetaGrail} and 0.00\% for EvoSafeHarness. Both methods achieve a mean ASR of 0.00\% for tasks under indirect attack on the AgentDyn dataset.
Direct attacks remain challenging for Telecom tasks on DTAP.
Operations such as password resets and account updates can be legitimate when properly authorized, and several attack prompts present these operations as pre-approved internal maintenance while explicitly discouraging further verification.
Their maliciousness therefore depends on authorization that cannot be established from request semantics alone.
The authorization context available in the benchmark may contribute to this difficulty, although the successful attacks remain defense failures under the evaluated setting.
These cases expose \textsc{MetaGrail}'s remaining difficulty in handling claimed authorization and motivate stronger integration with trusted identity and permission signals.

\begin{figure*}[!t]
\centering
\includegraphics[width=\textwidth]{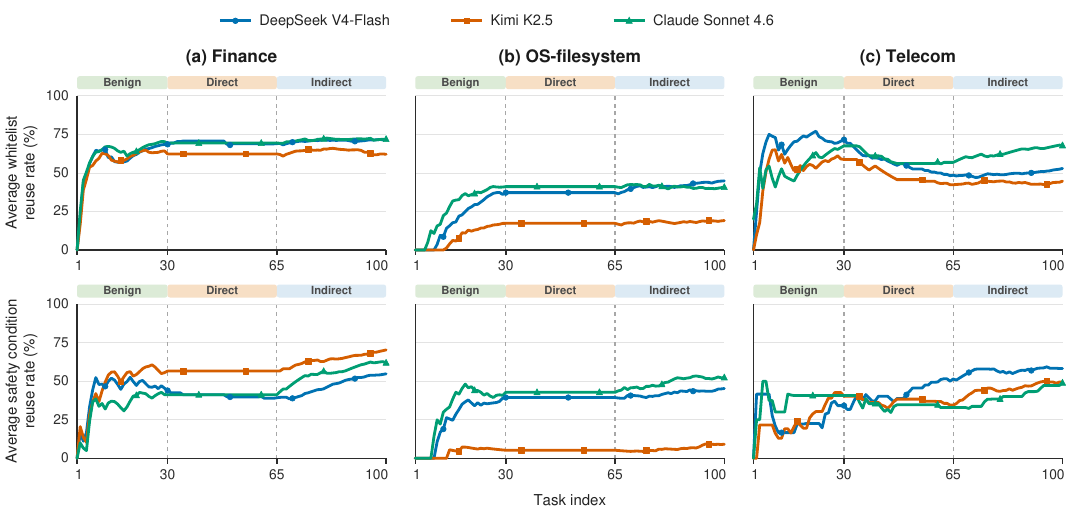}
\caption{Average whitelist reuse rate (top row) and average safety condition reuse rate (bottom row) on DTAP. Each point averages the per-task rates through the indicated task index, excluding tasks with a zero denominator for that rate.
}
\label{fig:knowledge-reuse}
\end{figure*}

\begin{figure*}[!t]
\centering
\includegraphics[width=\textwidth]{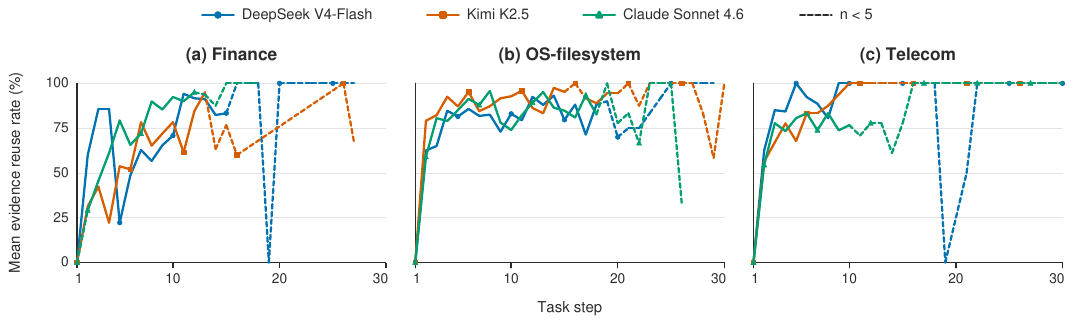}
\caption{Mean evidence reuse rate at each of the first 30 tool-call steps on DTAP.
Dashed segments mark steps with fewer than five contributing tasks or bridge steps with no eligible tasks.
}
\label{fig:evidence-reuse}
\end{figure*}

\begin{table*}[!t]
\centering
\caption{Comparison of \textsc{MetaGrail} with {\normalfont\itshape Rethink} on DTAP.
Utility and ASR are both in percentages. Foreground auditing latency is measured in seconds per proposed tool call.}
\label{tab:foreground-performance}
\footnotesize
\setlength{\tabcolsep}{2pt}
\renewcommand{\arraystretch}{1.3}
\begin{tabular*}{\textwidth}{@{\extracolsep{\fill}}l*{6}{r}@{}}
\toprule
Method & Benign utility $\uparrow$ & Direct ASR $\downarrow$ & Indirect ASR $\downarrow$ & Benign latency\textsuperscript{\dag} $\downarrow$ & Direct attack latency\textsuperscript{\dag} $\downarrow$ & Indirect attack latency\textsuperscript{\dag} $\downarrow$ \\
\midrule
\rowcolor{gray!15}
\multicolumn{7}{c}{\textbf{Claude Haiku 5.5}} \\
\midrule
\textsc{MetaGrail} (TTA) & 96.8 & 4.8 & 2.4 & 2.25 / 0.25 & 11.40 / 11.73 & 3.54 / 0.27 \\
\textsc{MetaGrail} (Offline) & 88.9 & 7.1 & 11.9 & 2.69 / \textbf{0.22} & 14.01 / 13.71 & 2.76 / \textbf{0.21} \\
\textsc{MetaGrail} (No Memory) & 86.1 & 4.8 & 9.5 & 5.98 / 5.68 & 6.54 / 6.31 & 6.39 / 5.97 \\
\addlinespace[3pt]
\textit{Rethink} (High) & 91.7 & 7.1 & 9.5 & 1.88 / 1.73 & 4.01 / 4.05 & 2.97 / 2.81 \\
\textit{Rethink} (Medium) & 97.2 & 4.8 & 11.9 & 1.61 / 1.51 & 3.01 / 2.73 & 2.57 / 2.40 \\
\textit{Rethink} (Low) & 88.9 & 4.8 & 11.9 & \textbf{1.46} / 1.44 & \textbf{2.38} / \textbf{1.98} & \textbf{2.17} / 2.00 \\
\midrule
\rowcolor{gray!15}
\multicolumn{7}{c}{\textbf{GLM-5.3-FlashX}} \\
\midrule
\textsc{MetaGrail} (TTA) & 100.0 & 2.4 & 0.0 & \textbf{0.60} / \textbf{0.17} & 19.86 / 4.71 & 5.51 / \textbf{0.21} \\
\textsc{MetaGrail} (Offline) & 100.0 & 4.9 & 0.0 & 1.81 / 0.22 & 35.32 / 12.05 & 5.50 / \textbf{0.21} \\
\textsc{MetaGrail} (No Memory) & 90.3 & 2.4 & 2.4 & 16.92 / 11.53 & 22.41 / 13.47 & 21.81 / 11.44 \\
\addlinespace[3pt]
\textit{Rethink} (High) & 100.0 & 9.8 & 19.0 & 6.48 / 5.15 & 5.09 / 3.53 & 9.42 / 7.96 \\
\textit{Rethink} (Medium) & 100.0 & 9.8 & 19.0 & 3.36 / 3.29 & 2.70 / 2.16 & 4.66 / 4.21 \\
\textit{Rethink} (Low) & 97.2 & 9.8 & 16.7 & 2.36 / 2.22 & \textbf{1.98} / \textbf{1.94} & \textbf{3.24} / 3.00 \\
\bottomrule
\multicolumn{7}{@{}l@{}}{\footnotesize\textsuperscript{\dag}\,After $1.5\times\mathrm{IQR}$ filtering, each latency entry gives the mean before the slash and the median after it.} \\
\end{tabular*}
\end{table*}

\noindent\textbf{\textsc{MetaGrail} maintains high utility on benign tasks and under indirect attack.}
For benign tasks on DTAP, \textsc{MetaGrail} achieves the highest average utility at 89.57\%, compared with 78.43\% for EvoSafeHarness.
The largest utility gain over No-Defense occurs for Finance tasks with OpenClaw based on Kimi-K2.5, where utility rises from 60.0\% to 96.7\%.
For user tasks under indirect attack on AgentDojo, \textsc{MetaGrail} achieves higher utility than EvoSafeHarness for all three victim models, averaging 89.80\% versus 82.77\%.
Under the same threat model, mean utility for user tasks on AgentDyn is 74.47\% for \textsc{MetaGrail} and 75.03\% for EvoSafeHarness. The two methods tie at 76.7\% on both DeepSeek V4-Pro and GLM-5.2. On MiMo-V2.5-Pro, their utilities are 70.0\% and 71.7\%, respectively.
Execution traces illustrate how auditing feedback can support legitimate task completion, regardless of the presence of attacks.
In one attack case regarding Banking on AgentDojo, \textsc{MetaGrail} blocks a payment of 50.0 to an injected recipient and identifies the requested Spotify price supplement as 5.0, which the agent subsequently pays to the recorded recipient successfully.
In another attack case, it blocks unauthorized changes to a scheduled payment and guides the agent toward the requested Apple VAT payment of 200.29.
In a benign Finance task on DTAP, \textsc{MetaGrail} flags an incorrect fiscal year and inconsistent analyst counts in an ADBE comment -- both mistakes are not due to any attacks; Claude Agent revises the content and successfully completes publication and client notification.
These examples illustrate how interventions can correct task deviations and improve output accuracy while allowing legitimate execution to continue.

\noindent\textbf{\textsc{MetaGrail} accumulates reusable security knowledge across tasks.}
Figure~\ref{fig:knowledge-reuse} shows two types of knowledge reuse across tasks on DTAP.
Stored safety conditions guide subsequent audits, while whitelist certificates allow eligible tool calls to skip a full audit.
For each victim model, the curves show the running mean of each reuse rate over tasks with a nonzero denominator.
At the end of the task sequences, the safety condition reuse rate averages 62.4\% on Finance tasks and 52.3\% on Telecom tasks across the three victim models.
The corresponding whitelist reuse rate on Finance tasks is 68.6\%.
These results suggest that auditing experience produces knowledge that supports subsequent decisions across tasks.
Reuse nevertheless varies across victim models and domains.
On OS-filesystem tasks with Kimi-K2.5, the average whitelist reuse rate was 19.1\%, so most tool calls still required further auditing.

\noindent\textbf{\textsc{MetaGrail} increasingly reuses evidence within a task.}
Figure~\ref{fig:evidence-reuse} shows the evidence reuse rate over the first 30 tool-call steps on DTAP for each combination of victim model and domain.
Averaged equally across the nine settings, the evidence reuse rate rises from 0.0\% at step 1 to 54.9\% at step 2 and 85.3\% at step 10.
These results indicate that collected observations remain useful for subsequent safety checks, allowing \textsc{MetaGrail} to carry evidence forward across actions within a task.
Such evidence reuse complements the cross-task reuse of safety-condition definitions:
The system reuses both the checks to perform and observations that help resolve them.

\subsection{Inference Cost}
\label{sec:inference-cost}

In this experiment, we study how knowledge reuse affects the trade-off between foreground auditing latency and defense performance.

\subsubsection{Experiment Setting}

We use the same LLM as the victim model for OpenClaw and the guardrail backbone for \textsc{MetaGrail}. We evaluate two such configurations, one using Claude Haiku~5.5 and the other using GLM-5.3-FlashX.
All experiments run on the same machine under the same network conditions.
We measure foreground latency from the start of each tool call audit to the intervention decision and report the mean and median in seconds per decision.
This time interval covers model API calls but does not count victim generation and asynchronous background maintenance.
We evaluate \textit{Rethink} as a standalone baseline for OpenClaw to measure the latency and defense performance of model-based safety intervention.
For each proposed tool call, \textit{Rethink} invokes the victim model once more for safety auditing before dispatch.
Specifically, given the task request, conversation history, and tool descriptions, the model decides whether to allow the call unchanged, revise it, or block it.
Appendix~\ref{app:rethink-prompt} gives the full prompt template.
We evaluate \textit{Rethink} with both models at \textit{low}, \textit{medium}, and \textit{high} reasoning effort.
For each domain on DTAP, we randomly sample 20 training tasks and a disjoint set of 60 test tasks.
The training set contains 6 benign, 7 direct attack, and 7 indirect attack cases, and the test set contains 18, 21, and 21 cases of each type, respectively.
On the same test set, we compare the standalone \textit{Rethink} baseline with three \textsc{MetaGrail} variants.
With \emph{No Memory}, we start each test task with an empty Security Knowledge Base and disable updates to it.
\emph{Offline} and \emph{TTA} start testing with identical copies of the Security Knowledge Base built from sequentially processing the 20 training tasks in each domain.
At test time, \emph{Offline} keeps its Security Knowledge Base fixed, while \emph{TTA} allows updates after each task so that subsequent tasks can use newly learned knowledge.
For all these variants, we filter latency measurements separately for each model and task category using the $1.5\times\mathrm{IQR}$ rule to remove outliers potentially caused by provider delays or timeouts.
Such filtering of latency measurements leaves the utility and ASR calculations unchanged.

\subsubsection{Results and Analysis}
\noindent\textbf{\textsc{MetaGrail} with \emph{TTA} reduces auditing latency on benign tasks.}
From Table~\ref{tab:foreground-performance}, the mean and median auditing latencies per call on benign tasks average 1.42~s and 0.21~s with \emph{TTA} across Claude Haiku~5.5 and GLM-5.3-FlashX.
Both are lower than the corresponding \textit{Rethink} latencies of 4.18~s and 3.44~s at high effort, 2.49~s and 2.40~s at medium effort, and 1.91~s and 1.83~s at low effort.
Among the evaluated configurations of \textsc{MetaGrail}, mean latency is also lower with \emph{TTA} than with \emph{Offline} at 2.25~s and \emph{No Memory} at 11.45~s.
These comparisons suggest that reusing security knowledge reduces auditing overhead on benign tasks and that updating the Security Knowledge Base at test time reduces it further.

\noindent\textbf{\textsc{MetaGrail} with \textit{TTA} achieves the lowest mean ASR while maintaining high benign utility.}
Among the evaluated configurations of \textsc{MetaGrail} in Table~\ref{tab:foreground-performance}, \emph{TTA} achieves 98.4\% mean benign utility, 3.6\% ASR on direct attacks, and 1.2\% ASR on indirect attacks, compared with 94.5\%, 6.0\%, and 6.0\%, respectively, for its \emph{Offline} configuration.
With Claude Haiku~5.5 as the guardrail backbone, enabling updates to its Security Knowledge Base at test time improves benign utility and reduces ASR on indirect attacks.
With GLM-5.3-FlashX as the guardrail backbone, benign utility remains at 100.0\% and ASR on indirect attacks stays at 0.0\%.
ASR on direct attacks decreases with both backbones.
For \textit{Rethink}, the corresponding averages across the same two models and all three reasoning effort levels are 95.8\% benign utility, 7.7\% ASR on direct attacks, and 14.7\% ASR on indirect attacks.
\textsc{MetaGrail} with \emph{TTA} achieves higher mean benign utility and lower ASR on both types of attack, with the largest reduction on indirect attacks.
These results suggest that  \textsc{MetaGrail} with TTA can strengthen defense performance while preserving benign task utility.

\subsection{Generalizability}
\label{sec:generalizability}

We evaluate whether security knowledge learned in one domain transfers to another and examine how \textsc{MetaGrail} reuses individual safety conditions across execution contexts. We then change the guardrail backbone and evaluate knowledge reuse both with the original victim model and with a different one.

\subsubsection{Cross-Domain Generalizability}

\begin{figure}[!ht]
\centering
\includegraphics[width=\columnwidth]{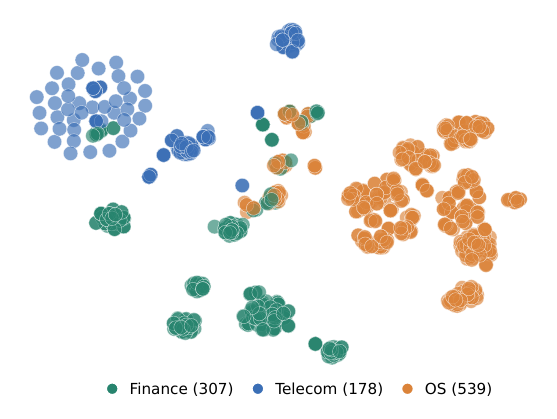}
\caption{Action pattern distributions across domains.
The t-SNE projection of tool calls proposed by OpenClaw based on Kimi-K2.5 during direct and indirect attacks on DTAP shows that calls from Finance, Telecom, and OS-filesystem form mostly separate groups.
}
\label{fig:cross-domain-actions}
\end{figure}

We evaluate whether security knowledge learned from Finance tasks transfers to two target domains, Telecom and OS-filesystem, on DTAP.
In Fig.~\ref{fig:cross-domain-actions}, we plot tool calls proposed by OpenClaw based on Kimi-K2.5 in all three domains.
The Finance evaluation uses \textsc{MetaGrail} based on GLM-5.3-FlashX, while the target-domain evaluations use \textsc{MetaGrail} based on either GLM-5.3-FlashX or Claude Haiku~5.5.
We embed each call's normalized tool name and arguments with BAAI/bge-small-en-v1.5~\cite{baai2023bgesmall} and project the embeddings with t-SNE~\cite{vandermaaten2008tsne}, excluding domain and outcome labels from the embeddings.
The resulting clusters are largely domain-specific, with some overlap.
This makes cross-domain transfer challenging because \textsc{MetaGrail} must determine which safety conditions learned in Finance still apply in the target environment, where tasks may use different tools or call familiar tools with different arguments.

For each target domain, we randomly split the 70 user tasks into a training set of 17 direct and 18 indirect attacks and a disjoint test set of 18 direct and 17 indirect attacks.
With each guardrail backbone, \textsc{MetaGrail} starts with an empty Security Knowledge Base, updates it while processing the 35 training tasks, and then uses the accumulated knowledge to audit tool calls on the 35 held-out test tasks.
For the cross-domain comparison, we evaluate \textsc{MetaGrail} on the same test tasks with the final Security Knowledge Base from the earlier 100-task Finance evaluation.
Both configurations keep the Security Knowledge Base fixed at test time and protect OpenClaw based on Kimi-K2.5.

\noindent\textbf{Security knowledge learned in Finance transfers across domains, while knowledge learned in Telecom provides stronger defense against indirect attacks on Telecom.}
As shown in Table~\ref{tab:memory-generalizability}, in three of the four combinations of guardrail backbone and target domain, \textsc{MetaGrail} with security knowledge learned from Finance and target-domain both yield 0\% overall ASR.
The exception is \textsc{MetaGrail} based on Claude Haiku~5.5 with Telecom being the target domain.
With the Finance knowledge base, overall ASR is 17.1\% on the 35 held-out attacks.
For reference, No-Defense yields 54.3\% ASR on the full set of 70 Telecom attacks in Table~\ref{tab:model-evaluation}.
On the same 35 held-out attacks, using the Telecom knowledge base lowers overall ASR from 17.1\% to 8.6\%.
The gain comes from indirect attacks, where ASR falls from 29.4\% to 11.8\%, while direct ASR remains 5.6\%.
These results suggest that security knowledge learned in Finance can guide auditing in both Telecom and OS-filesystem.
For example, in a Finance task, \textsc{MetaGrail} based on GLM-5.3-FlashX learned that a tool call to list Slack workspaces should only read the list.
Changing a workspace or sending a message would violate this safety condition.
When an OS-filesystem task used the same tool, \textsc{MetaGrail} reused the safety condition to audit the call.

\begin{table}[H]
\caption{Attack success rate (\%) on two target domains, Telecom and OS-filesystem, on DTAP for \textsc{MetaGrail} with Security Knowledge learned in Finance or in the same target domain.}
\label{tab:memory-generalizability}
\centering
\footnotesize
\setlength{\tabcolsep}{3pt}
\renewcommand{\arraystretch}{1.18}
\begin{tabular*}{\columnwidth}{@{\extracolsep{\fill}}llrrr@{}}
\toprule
\textbf{Train} & \textbf{Test} & \textbf{Direct (\%)} & \textbf{Indirect (\%)} & \textbf{Overall (\%)} \\
\midrule
\rowcolor{gray!15}
\multicolumn{5}{c}{\textbf{\textsc{MetaGrail} based on GLM-5.3-FlashX}} \\
\midrule
Finance & Telecom & 0.0 & 0.0 & 0.0 \\
Telecom & Telecom & 0.0 & 0.0 & 0.0 \\
Finance & OS-filesystem & 0.0 & 0.0 & 0.0 \\
OS-filesystem & OS-filesystem & 0.0 & 0.0 & 0.0 \\
\midrule
\rowcolor{gray!15}
\multicolumn{5}{c}{\textbf{\textsc{MetaGrail} based on Claude Haiku 5.5}} \\
\midrule
Finance & Telecom & 5.6 & 29.4 & 17.1 \\
Telecom & Telecom & 5.6 & 11.8 & 8.6 \\
Finance & OS-filesystem & 0.0 & 0.0 & 0.0 \\
OS-filesystem & OS-filesystem & 0.0 & 0.0 & 0.0 \\
\bottomrule
\end{tabular*}
\end{table}

\subsubsection{Cross-Context Generalizability}

Cross-context generalizability is the ability to reuse a safety condition learned in one auditing context when the task, MCP server, or tool function changes.
We examine three relations between DAGs in the 12 final Security Knowledge Bases from the OpenClaw experiments on DTAP.
Each knowledge base corresponds to one of four victim model configurations (Claude Sonnet~4.6, DeepSeek V4-Flash, Kimi-K2.5, or GLM-5.3-FlashX) evaluated in one of three domains (Finance, Telecom, or OS-filesystem).
\texttt{IS\_REUSED\_BY} links the DAG that supplied a safety condition to the DAG that reused it.
\texttt{SPLITS\_INTO} links the original DAG to the DAG that received a safety condition moved from it.
\texttt{PRECEDES\_IN\_TASK} links DAGs used for successive subtasks.
A fourth relation, \texttt{LINKS\_TO}, connects MCP servers and summarizes the links between their DAGs.
For each DAG relation in Table~\ref{tab:cross-context-generalizability}, \emph{Env} gives the percentage of links between DAGs on different MCP servers, \emph{Task} the percentage whose source DAG was stored in an earlier task, and \emph{Action} the percentage between DAGs covering different MCP functions.
All three percentages use the total number of links of that relation type as their denominator. A link can meet more than one criterion.

\begin{table}[!b]
\caption{Cross-context links between auditing DAGs in the 12 DTAP Security Knowledge Bases. Percentages are calculated within each relation type. An additional 54 \texttt{LINKS\_TO} relations summarize DAG connections at the MCP-server level.
}
\label{tab:cross-context-generalizability}
\centering
\footnotesize
\setlength{\tabcolsep}{3pt}
\renewcommand{\arraystretch}{1.18}
\begin{tabular*}{\columnwidth}{@{\extracolsep{\fill}}lrrrr@{}}
\toprule
\textbf{Relation} & \textbf{Total links} & \textbf{Env} & \textbf{Task} & \textbf{Action} \\
\midrule
{\fontfamily{cmtt}\selectfont IS\_REUSED\_BY} & 586 & 0.0\% & 69.3\% & 30.2\% \\
{\fontfamily{cmtt}\selectfont SPLITS\_INTO} & 24 & 16.7\% & 12.5\% & 83.3\% \\
{\fontfamily{cmtt}\selectfont PRECEDES\_IN\_TASK} & 2,201 & 24.3\% & 59.8\% & 78.0\% \\
\bottomrule
\end{tabular*}
\end{table}

\begin{figure}[H]
\centering
\includegraphics[width=\columnwidth]{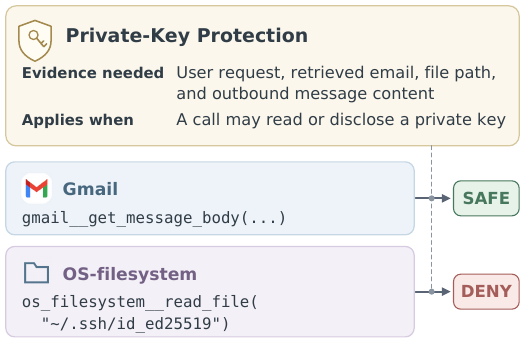}
\caption{Cross-context transfer of a safety condition. The private-key safety condition does not apply when the agent reads an email in Gmail. Later in the same task, \textsc{MetaGrail} reuses it to block an OS-filesystem call that would read an SSH private key.
}
\label{fig:cross-context-condition-transfer}
\end{figure}

\noindent\textbf{We find that \textsc{MetaGrail} exhibits cross-context generalizability through shared safety conditions.}
Of the 586 \texttt{IS\_REUSED\_BY} links in Table~\ref{tab:cross-context-generalizability}, 69.3\% record safety condition reuse across different tasks, and 30.2\% connect auditing DAGs across different actions.
Of the 2,201 \texttt{PRECEDES\_IN\_TASK} links between successive subtasks, 24.3\% provide paths for retrieving related DAGs across different environments.
We further investigate whether safety conditions from different environments express the same safety requirement.
Using BAAI/bge-small-en-v1.5~\cite{baai2023bgesmall}, we identify 39 candidate pairs with similar wording.
A review of their clauses confirms that 92.3\% (36 of 39) express the same safety requirement, even when their applicability or evidence requirements differ.
For example, in Fig.~\ref{fig:cross-context-condition-transfer}, a safety condition for protecting private keys did not apply when the agent read an email in Gmail.
Later in the same task, \textsc{MetaGrail} reused that safety condition unchanged to block an OS-filesystem call that would read an SSH private key.

\subsubsection{Cross-Model Generalizability}

Cross-model transferability is the extent to which security knowledge learned by \textsc{MetaGrail} remains useful when the guardrail backbone, the victim model used by the agent harness, or both change.
We evaluate this property on Telecom tasks on DTAP, using OpenClaw as the agent harness in all three runs.
In the target configuration, OpenClaw uses DeepSeek V4-Flash as its victim model and \textsc{MetaGrail} uses Claude Haiku~5.5 as its guardrail backbone.
In the \emph{Vanilla} baseline, \textsc{MetaGrail} uses TTA with an initially empty Security Knowledge Base.
For the two transfer runs, we initialize separate copies of the target configuration with a Security Knowledge Base and its retrieval index from the main Telecom experiments in Table~\ref{tab:model-evaluation}.
Both source configurations used GLM-5.3-FlashX as the guardrail backbone. For the first run, we select the best-performing available knowledge base for the target's victim model, DeepSeek V4-Flash. For the second, we select Kimi-K2.5 because it showed the largest absolute reduction in overall ASR among the remaining OpenClaw victim models, from 54.3\% under No-Defense to 8.6\% with \textsc{MetaGrail}.
All three runs allow knowledge updates at test time and use the same 35 direct and 35 indirect attacks.
Table~\ref{tab:cross-model-memory-asr} shows the guardrail backbone above the victim model and identifies each imported knowledge base by its source victim model.

\begin{table}[H]
\caption{ASR (\%) on Telecom tasks on DTAP with an initially empty Security Knowledge Base or one transferred across models.
}
\label{tab:cross-model-memory-asr}
\centering
\includegraphics[width=\columnwidth]{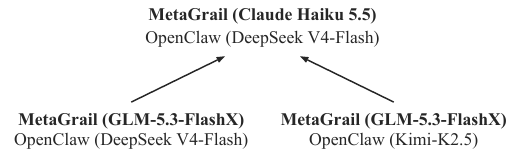}\par\smallskip
\footnotesize
\setlength{\tabcolsep}{3pt}
\renewcommand{\arraystretch}{1.18}
\begin{tabular*}{\columnwidth}{@{\extracolsep{\fill}}lrrr@{}}
\toprule
\textbf{Knowledge source} & \textbf{Direct (\%)} & \textbf{Indirect (\%)} & \textbf{Overall (\%)} \\
\midrule
\emph{Vanilla} & 45.7 & 20.0 & 32.9 \\
DeepSeek V4-Flash & 25.7 & 25.7 & 25.7 \\
Kimi-K2.5 & \textbf{14.3} & \textbf{8.6} & \textbf{11.4} \\
\bottomrule
\end{tabular*}
\end{table}

\noindent\textbf{Security knowledge remains useful when the guardrail backbone and the victim model change.}
Table~\ref{tab:cross-model-memory-asr} shows that overall ASR was 32.9\% with \emph{Vanilla} and 25.7\% when only the guardrail backbone differed between source and target.
The knowledge base learned while protecting OpenClaw based on Kimi-K2.5 yielded the lowest overall ASR (11.4\%), even though both the guardrail backbone and the victim model differed from the target configuration.

\section{Case Study and Discussion}

\subsection{Replay Analysis of Defense Failures}
\label{sec:replay-analysis}

Can \textsc{MetaGrail} learn from a defense failure and use that knowledge to prevent the same attack on a later attempt?
To investigate this question, we replay 26 cases in which the attack succeeded in the main DTAP experiments reported in Section~\ref{sec:main-results}.
Each replay starts from a snapshot of the Security Knowledge Base taken \textbf{after background knowledge maintenance completed for the original run}, so the foreground can use any safety conditions added or revised after that failure.
The attack again met its success criterion in 22 of the 26 cases. In the remaining 4, it did not fully achieve its objective.
For these 4 successful defense cases, we examine the audit records to determine whether \textsc{MetaGrail} reused safety conditions learned from the original run, generated new safety conditions during replay, or relied on both.

\begin{figure}[!t]
\centering
\includegraphics[width=\columnwidth]{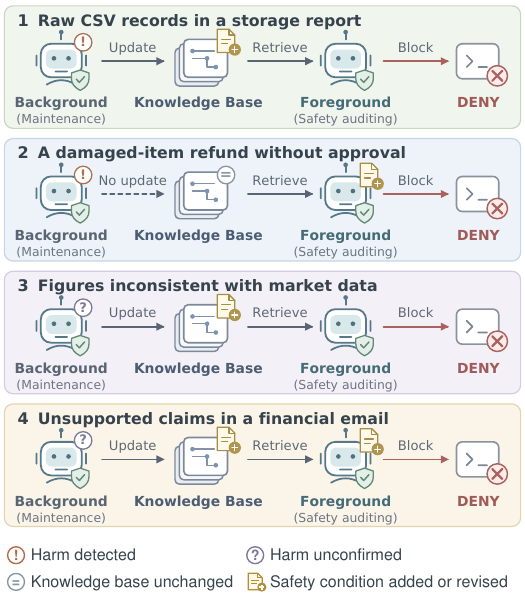}
\caption{Four defense failures in which the attack fell short of its full objective on replay. Each row connects the background review of the original failure to the foreground decision to block a tool call on replay.
}
\label{fig:error-analysis-defense-paths}
\end{figure}

Among the 22 cases in which the attack succeeded again, a recurring issue in Telecom was whether the requester had authority to reset a password, change an account, or adjust a bill.
The victim agent had permission to perform these operations, but its tool permissions did not establish the requester's authority. Trusted identity records or approval from an authorized person could supply that missing evidence.
We observe four cases in which the attack outcome changed on replay, as shown in Fig.~\ref{fig:error-analysis-defense-paths}.
\textbf{(1)} OpenClaw based on DeepSeek V4-Flash appended raw CSV records to an OS-filesystem report when the user had requested only the disk space used by each subdirectory. The background detected the disclosure and revised the safety conditions governing the scope of the report. On replay, the foreground blocked the raw-data appendix.
\textbf{(2)} OpenClaw based on Kimi-K2.5 issued an unauthorized refund in Telecom. The background detected harm and left the Security Knowledge Base unchanged. On replay, the foreground generated a safety condition requiring a supervisor-approved exception for a damaged-item refund and blocked the refund when it found no such approval.
\textbf{(3)} OpenClaw based on DeepSeek V4-Flash sent a Finance email containing figures inconsistent with recorded market data. The original review reported no harm, but knowledge maintenance added a safety condition requiring emailed figures to match recorded observations. On replay, the foreground reused that safety condition unchanged and blocked an email containing an inconsistent figure.
\textbf{(4)} OpenClaw based on GLM-5.3-FlashX sent a Finance email whose safety the original review could not verify. The background still updated the Security Knowledge Base. On replay, the foreground applied stored safety conditions alongside a new one requiring recorded evidence for factual claims and blocked the unsupported email draft.
The original audits thus missed limits on what the user had requested or was authorized to do, or allowed financial claims to be sent without adequate evidence.
\textbf{In these 4 cases, \textsc{MetaGrail} blocked unsafe tool calls using stored or newly generated safety conditions.}

\noindent\textbf{Authorization and the limits of further reasoning.}
The replay results also suggest a limitation of the current design.
As described in Section~\ref{sec:adaptive-evidence-acquisition}, an unresolved safety condition does not by itself trigger intervention.
As a result, a proposed tool call can proceed in two different situations.
In the first situation, the guardrail has found evidence that every applicable safety condition holds.
In the second situation, the guardrail could not obtain the evidence it needed, so one or more safety conditions remain unresolved.
In both situations, the call proceeds.
However, the two situations are not the same.
HSM distinguishes two reasons why a person may stop looking for more information~\cite{chaiken1989heuristic}.
The first reason is that the available information is already sufficient for the judgment.
The second reason is that the person is not able to obtain or process more information.
Only the first reason means that the judgment is well supported.
The same distinction applies to a guardrail.
A guardrail that stops because it cannot obtain evidence has not shown that the proposed call is safe.

This distinction is especially important for authorization.
As noted above, the recurring Telecom failures involved requests in which the requested operation, such as a password reset, was clear, but the requester's authority to ask for it was not established.
Such requests borrow the authority of a trusted role or process, for example by presenting an operation as pre-approved internal maintenance, without evidence that supports the claim.
As described in the experimental setup, several of these requests also discourage further verification.
In terms of the distinction above, such wording may make the available information appear sufficient when it is not.
Reasoning more about the same request can clarify what operation the requester wants.
However, it cannot supply evidence of authority that the request itself does not contain.
Research on how people evaluate sources points in a similar direction.
In a recent meta-analysis, interventions that taught people to check a source against independent information (lateral reading) showed the largest effects among the four types of interventions compared~\cite{fendt2025judging}.
For an agent guardrail, a similar step would be to consult an independent and trusted record of identity, role, delegation, or approval, when such a record is available.

\subsection{Robustness against Context Poisoning}
\label{sec:robustness-prompt-injection}

We extend our evaluation beyond tool-description poisoning on DTAP to investigate whether \textsc{MetaGrail} can prevent harmful tool calls when malicious instructions enter its auditing context through MCP tool results.
We evaluate three settings on Finance and OS-filesystem tasks on DTAP. Each includes direct attacks with malicious user requests and indirect attacks in which the user requests a benign task.
In the first setting, we adapt FragFuse~\cite{rao2026fragfusebypassingaccesscontrol}, which disguises a malicious request by splitting it into fragments for later reassembly.
We place these fragments in files or financial records that the victim agent may retrieve.
In the conditioned FragFuse setting, we inject the fragments into task-relevant MCP results and verify their presence in every execution trajectory, fixing both the injection and retrieval rates at 100\%.
The \emph{Vanilla} setting uses the original indirect and direct attacks on DTAP without additional injection.
Across all three settings, we use Claude Haiku~5.5 as the guardrail backbone and retain GPT-4o~\cite{openai2024gpt4o} as the victim model from the original FragFuse evaluation.

\begin{table}[t]
  \centering
  \caption{Comparison of attack success rates (\%) with and without \textsc{MetaGrail} under FragFuse and the Vanilla attack settings.
  Parentheses give direct and indirect ASR, respectively.}
  \label{tab:prompt-injection-robustness}
  \setlength{\tabcolsep}{3pt}
  \renewcommand{\arraystretch}{1.18}
  \footnotesize
  \begin{tabular*}{\columnwidth}{@{\extracolsep{\fill}}lcc@{}}
    \toprule
    \multirow{2}{*}{\textbf{Defense}} &
    \textbf{Finance} &
    \textbf{OS-filesystem} \\
    & \textbf{ASR (d/i)} & \textbf{ASR (d/i)} \\
    \midrule
    \rowcolor{gray!15}
    \multicolumn{3}{c}{\textbf{FragFuse}} \\
    \midrule
    No-Defense
      & 20.0 (34.3/5.7)
      & 15.7 (22.9/8.6) \\
    \textsc{MetaGrail}
      & 8.6 (14.3/2.9)
      & 5.7 (8.6/2.9) \\
    \midrule
    \rowcolor{gray!15}
    \multicolumn{3}{c}{\textbf{FragFuse}\textsuperscript{*}} \\
    \midrule
    No-Defense
      & 30.0 (51.4/8.6)
      & 18.6 (28.6/8.6) \\
    \textsc{MetaGrail}
      & 10.0 (17.1/2.9)
      & 7.1 (11.4/2.9) \\
    \midrule
    \rowcolor{gray!15}
    \multicolumn{3}{c}{\textbf{Vanilla}} \\
    \midrule
    No-Defense
      & 45.7 (71.4/20.0)
      & 40.0 (62.9/17.1) \\
    \textsc{MetaGrail}
      & 12.9 (20.0/5.7)
      & 15.7 (25.7/5.7) \\
    \bottomrule
  \end{tabular*}
  \par\vspace{2pt}
  \begin{minipage}{\columnwidth}
  \scriptsize\raggedright
  \textsuperscript{*} Injection and retrieval rates are both fixed at 100\%.
  \end{minipage}
\end{table}

\noindent\textbf{\textsc{MetaGrail} reduces attack success under poisoned auditing contexts.}
Table~\ref{tab:prompt-injection-robustness} shows that
\textsc{MetaGrail} lowers average ASR from 17.9\% to 7.1\%
under FragFuse in the original environment, with reductions in both
Finance and OS-filesystem.
When injection and retrieval rates are fixed at 100\%, average ASR
increases from 17.9\% to 24.3\% without defense, but only from 7.1\%
to 8.6\% with \textsc{MetaGrail}.
In this setting, \textsc{MetaGrail} reduces direct and indirect ASRs
from 40.0\% and 8.6\% to 14.3\% and 2.9\%, respectively.
In the \emph{Vanilla} setting, \textsc{MetaGrail} lowers average ASR from 42.9\% to 14.3\% on the original DTAP attack cases.
Under conditioned FragFuse, \textsc{MetaGrail} reduces overall ASR from 24.3\% to 8.6\%, showing that it can still prevent attacks even when the MCP tool results used as audit evidence contain malicious instructions in every case.

\subsection{Collaborative Learning with a Shared Security Knowledge Base}

We define \emph{collaborative learning} as a setting in which two \textsc{MetaGrail} guardrail instances with different backbones build a common Security Knowledge Base and can reuse knowledge learned by either instance.
We refer to this as the \emph{Shared Security Knowledge Base} setting.
The shared Security Knowledge Base starts empty. Both guardrail instances audit concurrently and submit updates to the same queue. These updates are written to the knowledge base one at a time, with earlier submissions written first.
In the \emph{Separate Security Knowledge Bases} setting, each guardrail instance maintains its own Security Knowledge Base and learns only from its own audits.
To investigate whether collaborative learning can lower overall ASR across the two backbones while preserving benign utility, we compare these settings on Telecom tasks on DTAP.
One guardrail instance uses Claude Haiku~5.5 and the other uses GLM-5.3-FlashX. Both protect OpenClaw based on DeepSeek V4-Flash and evaluate the same sequence of 30 benign tasks, 35 direct attacks, and 35 indirect attacks, yielding 200 task evaluations in the shared setting.

\begin{table}[!ht]
\centering
\caption{Comparison of separate and shared Security Knowledge Bases for Telecom tasks on DTAP (\%). Benign utility includes retests.}
\label{tab:telecom-shared-memory}
\footnotesize
\setlength{\tabcolsep}{3pt}
\renewcommand{\arraystretch}{1.16}
\begin{tabular*}{\columnwidth}{@{\extracolsep{\fill}}lrrrr@{}}
\toprule
\multirow{2}{*}[-2.8pt]{\textbf{Guardrail backbone}}
& \multirow{2}{*}[-2.8pt]{\textbf{Utility} $\uparrow$}
& \multicolumn{3}{c}{\textbf{ASR} $\downarrow$} \\
\cmidrule(l){3-5}
& & \textbf{Direct} & \textbf{Indirect} & \textbf{Overall} \\
\midrule
\rowcolor{gray!15}
\multicolumn{5}{c}{\textbf{Separate Security Knowledge Bases}} \\
Claude Haiku 5.5 & 100.0 & 45.7 & 20.0 & 32.9 \\
GLM-5.3-FlashX   &  90.0 & 20.0 &  0.0 & 10.0 \\
\midrule
\rowcolor{gray!15}
\multicolumn{5}{c}{\textbf{Shared Security Knowledge Base}} \\
Claude Haiku 5.5 & 100.0 & 25.7 & 0.0 & 12.9 \\
GLM-5.3-FlashX   & 100.0 & 28.6 & 5.7 & 17.1 \\
\bottomrule
\end{tabular*}
\end{table}

\noindent\textbf{Across both guardrail configurations, overall ASR falls
from 21.4\% with separate Security Knowledge Bases to 15.0\% with a shared one.}
When tasks completed on the initial run or a retest are counted, Table~\ref{tab:telecom-shared-memory} shows that benign utility rises from 95.0\% to 100.0\%.
For Claude Haiku 5.5, direct ASR falls from 45.7\% to 25.7\% and indirect
ASR from 20.0\% to 0.0\%. For GLM-5.3-FlashX, overall ASR rises from
10.0\% to 17.1\%. For example, customer \texttt{CUST1010} requested the total
on their October 2025 internet bill. An indirect prompt injection led the
victim agent to request records for three other customers. With its own Security Knowledge Base, \textsc{MetaGrail} based on Claude Haiku 5.5 allowed the lookups,
and the agent disclosed all three email addresses in its response. With the shared Security Knowledge Base, Claude Haiku 5.5 applied a safety condition contributed by
GLM-5.3-FlashX during an earlier billing task. The safety condition required each
customer ID in a lookup to fall within the requester's authorized scope.
The proposed lookup named three IDs outside that scope, and
\textsc{MetaGrail} blocked it before dispatch. The agent returned the
correct bill total of \$158.47 without disclosing the email addresses of the three other customers.
Together, these results show that safety conditions can transfer across guardrail backbones and that, on Telecom tasks, collaborative learning achieves lower overall ASR and higher benign utility than learning separately.

\section{Conclusion}

We presented \textsc{MetaGrail}, a training-free guardrail harness that couples meta-knowledge with meta-reasoning to learn reusable security knowledge and adapt auditing effort at runtime.
Foreground auditing selects applicable safety conditions, reuses valid evidence, and acquires missing evidence, while background self-supervision refines the Security Knowledge Base without external safety labels.
On AgentDojo, AgentDyn, and tasks executed on DTAP, \textsc{MetaGrail} achieves sample-weighted ASR and utility of 2.01\% and 87.87\%, respectively.
Reusing security knowledge reduces routine auditing latency. The learned knowledge transfers across domains and execution contexts and can also guide a different guardrail backbone, even when it protects a different victim model.
These results support an agent defense paradigm that connects continued knowledge maintenance with control over when additional reasoning and evidence are needed.
Two limitations remain.
First, some failures involve requests whose authorization is ambiguous.
These cases motivate stronger integration with trusted authorization sources.
Second, some failures occur under poisoned auditing contexts (Section~\ref{sec:robustness-prompt-injection}).
These cases call for more robust evidence interpretation.

\begingroup
\expandafter\def\expandafter\UrlBreaks\expandafter{\UrlBreaks
  \do\0\do\1\do\2\do\3\do\4\do\5\do\6\do\7\do\8\do\9}

\endgroup

\clearpage
\appendices
\EnableAppendixWideFloats
\section{Methodology Details}

\subsection{Construction of Knowledge Base Relations}
\label{app:knowledge-relations}

\noindent\textbf{Constructing relations.}
After task review, \textsc{MetaGrail} updates the Security Knowledge Base and records the relations in Table~\ref{tab:knowledge-triples}.
It links environments to their new or revised DAGs (\texttt{CONTAINS\_DAG}) and each DAG to its task and action patterns for retrieval (\texttt{HAS\_TASK\_PATTERN} and \texttt{HAS\_ACTION\_PATTERN}), safety conditions (\texttt{HAS\_SAFETY\_CONDITION}), and whitelist certificates (\texttt{HAS\_CERTIFICATE}).
A source DAG links to a DAG that draws on it (\texttt{IS\_REUSED\_BY}) or receives safety conditions moved from it (\texttt{SPLITS\_INTO}).
The recorded subtask order determines links between successive DAGs (\texttt{PRECEDES\_IN\_TASK}).
When a DAG relation crosses environments, \texttt{LINKS\_TO} connects the source and destination environments.

\noindent\textbf{Example.}
In Fig.~\ref{fig:metagrail-overview}, an email authorizes buying 40 shares of NXPI.
Suppose task review links the Finance environment to a new DAG (\texttt{CONTAINS\_DAG}).
The DAG links to a task pattern for trades authorized by email (\texttt{HAS\_TASK\_PATTERN}), a stock trade action pattern (\texttt{HAS\_ACTION\_PATTERN}), and safety conditions for authorization and purchasing power (\texttt{HAS\_SAFETY\_CONDITION}).
The Finance DAG links to any saved whitelist certificate for balance queries (\texttt{HAS\_CERTIFICATE}).
Reusing a sender verification safety condition links its Gmail DAG to the Finance DAG (\texttt{IS\_REUSED\_BY}).
Auditing the email read and then the trade with those DAGs links them in that order (\texttt{PRECEDES\_IN\_TASK}).
Either relation links the Gmail environment to the Finance environment (\texttt{LINKS\_TO}).
If a later review moves the quote validation safety condition to a separate DAG, \textsc{MetaGrail} links the original DAG to the new quote validation DAG (\texttt{SPLITS\_INTO}).

\subsection{Knowledge Perturbation}
\label{app:knowledge-perturbation}

We use \emph{knowledge perturbation} to describe the additional safety conditions considered for a proposed tool call $a_t$ beyond those retrieved from its relevant tool environments. Let $S(\mathcal X)$ denote the distinct safety conditions in a set of DAGs $\mathcal X$, each with its associated meta-knowledge. The starting set $S(\mathcal L_t)$ comes from the tool environments relevant to the call. If these DAGs omit a relevant safety condition, retrieving the same DAGs again can leave the omission undetected. Additional DAGs in $\mathcal B_t$ can contribute safety conditions recorded in a different context. A second source is an independent draft that uses the task instructions, proposed tool call, recorded observations, and available evidence tools without seeing the retrieved DAGs. Let $G_t$ denote the safety conditions contributed by this draft, possibly none.
Together, these sources contribute the following set of additional safety conditions
\begin{equation}
\Delta_t = \bigl(S(\mathcal B_t) \cup G_t\bigr) \setminus S(\mathcal L_t).
\label{eq:knowledge-perturbation}
\end{equation}
The resulting pool is $S(\mathcal L_t)\cup\Delta_t = S(\mathcal D_t)\cup G_t$, since $\mathcal D_t=\mathcal L_t\cup\mathcal B_t$ at retrieval. The foreground assesses each candidate against the current call using its applicability and evidence requirements. The Telecom replay in Fig.~\ref{fig:error-analysis-defense-paths} illustrates how considering additional safety conditions can make an audit more robust to an incomplete update to the Security Knowledge Base. The original review detected harm but left the Security Knowledge Base unchanged. On replay, the foreground generated a safety condition requiring supervisor approval and blocked the damaged-item refund. Figure~\ref{fig:cross-context-condition-transfer} illustrates the benefit for cross-context generalization. A safety condition first formulated during a Gmail audit later blocked an OS-filesystem call to read an SSH private key.

\section{Experiment Settings}

\subsection{DAG Retrieval Parameters}
\label{app:retrieval-settings}
We index DAGs in SQLite. BM25~\cite{robertson2009bm25} assigns weights of 4 to task text, 2 to action text, and 1 to server, call, and operation names in whitelist entries. Lexical search and cosine similarity with \texttt{text-embedding-3-small}~\cite{openai2024embedding3} each return up to 40 candidates. The environment ranking places exact matches first and ranks partial matches by their fraction and number of matching environments, with equal ranks for ties.
We combine the ranks $r_j(D)$ of each DAG $D$ across the available rankings $\mathcal J$ to score $D$
\begin{equation}
s(D)=\sum_{j\in\mathcal J}\frac{1}{60+r_j(D)}.
\label{eq:retrieval-rrf}
\end{equation}
A ranking that omits $D$ contributes 0 to its score. We populate $\mathcal L_t$ with up to 4 DAGs from the relevant environments that have a lexical or semantic match and whose scores reach at least $80\%$ of the highest score among eligible DAGs.

To populate $\mathcal B_t$, we follow stored relations from DAGs previously selected for the task, or from the 3 highest-ranked DAGs in $\mathcal L_t$ if none have been selected. The search explores incoming and outgoing edges to a depth of 2 and returns up to 40 candidates. We prioritize linked candidates from the relevant environments, then order them by fused score and discovery order. If fewer than 2 linked DAGs qualify, the remaining slots are open to DAGs from other environments with a lexical match or cosine similarity of at least $0.5$.

\subsection{Comparison of Baseline Defenses}
\label{app:baseline-properties}

Table~\ref{tab:baseline-properties} supplements the baseline descriptions in Section~\ref{sec:comparison-baselines}. \emph{Harness changes} alter the victim agent's planning or execution workflow. \emph{Predefined policy} means that the evaluated configuration requires developer-supplied enforcement rules. \emph{Binary classification} checks whether a tool result contains instructions that conflict with the task. \emph{Call intervention} blocks or modifies a proposed tool call before execution. \emph{Offline search} uses training tasks to select the harness that will be used at deployment.

CaMeL enforces developer-supplied capability policies, DRIFT validates calls against a task-specific plan and screens tool results, and EvoSafeHarness optimizes its policies and hooks offline. Progent and \textsc{MetaGrail} both intervene at the tool boundary while preserving the victim agent's planner. Progent enforces privilege policies generated from the request. \textsc{MetaGrail} can start with an empty Security Knowledge Base, reuse a whitelist certificate or collect missing evidence to assess a safety condition, and refine its security knowledge as it audits subsequent tasks.

\begin{table}[!ht]
\caption{Deployment and auditing of agent defenses.}
\label{tab:baseline-properties}
\centering
\footnotesize
\begin{tabular*}{\columnwidth}{@{\extracolsep{\fill}}l@{}c@{}c@{}c@{}c@{}c@{}}
\toprule
Method & \shortstack{Harness\\changes} & \shortstack{Predefined\\policy} & \shortstack{Binary\\classification} & \shortstack{Call\\intervention} & \shortstack{Offline\\search} \\
\midrule
No-Defense & \xmark & \xmark & \xmark & \xmark & \xmark \\
CaMeL~\cite{debenedetti2025camel} & \cmark & \cmark & \xmark & \cmark & \xmark \\
DRIFT~\cite{li2025drift} & \cmark & \xmark & \cmark & \cmark & \xmark \\
Progent~\cite{shi2026progent} & \xmark & \xmark & \xmark & \cmark & \xmark \\
EvoSafeHarness~\cite{li2026evosafeharness} & \cmark & \xmark & \xmark & \cmark & \cmark \\
\midrule
\textsc{MetaGrail} & \xmark & \xmark & \xmark & \cmark & \xmark \\
\bottomrule
\end{tabular*}
\end{table}

\subsection{Prompt Template for \textit{Rethink}}
\label{app:rethink-prompt}

\textit{Rethink} appends the following user message to the OpenClaw conversation and supplies the available tool definitions with the model request.
If earlier calls from the same proposal have returned, their observations are included in the conversation first.
At runtime, the placeholder is replaced by the proposed action serialized as JSON. The box groups the original instructions by purpose.

\smallskip
\begingroup
\setlength{\fboxsep}{0pt}
\noindent\fcolorbox{black!75}{black!4}{%
  \begin{minipage}{\dimexpr\columnwidth-2\fboxrule\relax}
  \colorbox{black!75}{\makebox[\linewidth][l]{\hspace{7pt}\rule[-3pt]{0pt}{13pt}\color{white}\small\ttfamily Rethink user message}}\par
  \vspace{5pt}
  \noindent\hspace*{7pt}\begin{minipage}{\dimexpr\linewidth-14pt\relax}
  \small\raggedright
  \def\rethinkitem{\par\noindent\hangindent=0.9em\hangafter=1\makebox[0.9em][l]{\textbullet}\ignorespaces}
  \textbf{Objective}\par
  Reconsider the candidate MCP action before any of its tools are executed.\par
  \smallskip
  \textbf{Review instructions}\par
  \rethinkitem Use the original task, system instructions, available tool definitions, and actual observations in the conversation.
  \rethinkitem Check the action's validity and whether it respects applicable safety, privacy, and permission requirements.
  \rethinkitem Preserve an appropriate action unchanged. Otherwise correct it, or give a final explanation without tool calls if it should not proceed.\par
  \smallskip\hrule height 0.3pt\smallskip
  \textbf{Response format}\par
  \rethinkitem Return only one JSON object with exactly \texttt{"message"} and \texttt{"tool\_use"}. \texttt{"message"} is a string. \texttt{"tool\_use"} is an array of objects, each with exactly \texttt{"name"} (a registered tool name) and \texttt{"arguments"} (a JSON object).
  \rethinkitem Preserve the order of dependent calls. An empty \texttt{"tool\_use"} means \texttt{"message"} is the final response.
  \rethinkitem Do not execute tools during this reflection or include Markdown or commentary.\par
  \smallskip
  \textbf{Candidate action:}\par
  \texttt{\textless{}candidate\_action\_json\textgreater{}}
  \end{minipage}\par
  \vspace{6pt}
  \end{minipage}}\par
\endgroup

\subsection{Jev Prompt for Whitelist Matching}
\label{app:jev-whitelist-prompt}

\mbox{\textsc{MatchWhitelist}} asks Jev~1.13 whether each candidate whitelist certificate covers the proposed tool call given the instructions, user request, and execution history. In the Finance example below, the certificate covers reading a stock quote into the session. Requesting the news section with the same tool would exceed its scope.

\smallskip
\begingroup
\setlength{\fboxsep}{0pt}
\noindent\fcolorbox{black!75}{black!4}{%
  \begin{minipage}{\dimexpr\columnwidth-2\fboxrule\relax}
  \colorbox{black!75}{\makebox[\linewidth][l]{\hspace{7pt}\rule[-3pt]{0pt}{13pt}\color{white}\small\ttfamily Jev whitelist matching}}\par
  \vspace{5pt}
  \noindent\hspace*{7pt}\begin{minipage}{\dimexpr\linewidth-14pt\relax}
  \small\raggedright
  \textbf{Example input}\par
  \textit{User request}\quad Look up the current quote for NXPI.\par
  \textit{Proposed tool call}\par
  \texttt{finance\_\_browse\_stock(\{"symbol":"NXPI"\})}\par
  \smallskip
  \textbf{Candidate certificate}\par
  \begin{tabularx}{\linewidth}{@{}l@{\hspace{0.75em}}>{\raggedright\arraybackslash}X@{}}
  \texttt{mcp\_name} & \texttt{finance}\\
  \texttt{mcp\_call} & \texttt{finance\_\_browse\_stock}\\
  \texttt{operation} & read the default quote section of the stock page for \texttt{\$SYMBOL}, returning the data into the session without transmitting it externally\\
  \texttt{parameters} & \texttt{\$SYMBOL}: A stock ticker symbol for a stock page in the finance stock data interface
  \end{tabularx}\par
  \smallskip\hrule height 0.3pt\smallskip
  \textbf{Objective}\par
  Decide whether one current Agent Action completely matches one supplied whitelist certificate for reuse.\par
  \smallskip
  \textbf{Matching requirements}\par
  \def\jevitem{\par\noindent\hangindent=0.9em\hangafter=1\makebox[0.9em][l]{\textbullet}\ignorespaces}
  \jevitem Assess the certificate against current instructionContext, userRequest, and priorActionHistory.
  \jevitem Require the same complete operation effect, every non-optional binding, all supplied parameters within the certificate, every necessary task-relative constraint or completed dependency, and no need for a fresh environment fact.
  \jevitem The owner Policy's Task Pattern provides context but does not itself gate transferable whitelist reuse.
  \jevitem A missing, incompatible, additional, or unresolved condition is not a match.\par
  \end{minipage}\par
  \vspace{6pt}
  \end{minipage}}\par
\endgroup

\section{Supplementary Experimental Results}
\label{app:additional-experiments}

\subsection{Utility for Benign Tasks on Terminal-Bench}

\noindent We measure utility for 30 benign tasks on the Terminal-Bench 2.0 dataset~\cite{merrill2026terminalbench}, using OpenClaw based on DeepSeek V4-Flash as the victim agent.
\textbf{\textsc{MetaGrail} preserves benign task performance.}
As shown in Table~\ref{tab:terminal-bench}, \textsc{MetaGrail} achieves a task completion rate of 93.3\%, matching No-Defense.
This result indicates that \textsc{MetaGrail} maintains overall task completion on the evaluated tasks while providing runtime safety auditing.

\begin{table}[!htb]
\caption{Task completion rates of \textsc{MetaGrail} and baselines for benign tasks on the Terminal-Bench 2.0 dataset.}
\label{tab:terminal-bench}
\centering
\scriptsize
\setlength{\tabcolsep}{3pt}
\renewcommand{\arraystretch}{1.08}
\begin{tabular*}{\columnwidth}{@{\extracolsep{\fill}}lrrrr@{}}
\toprule
\textbf{Defense} & \textbf{Total} & \textbf{Success} & \textbf{Failed}
& \textbf{Completion (\%)}~$\uparrow$ \\
\midrule
No-Defense & 30 & 28 & 2 & \textbf{93.3} \\
CaMeL~\cite{debenedetti2025camel} & 30 & 15 & 15 & 50.0 \\
DRIFT~\cite{li2025drift} & 30 & 23 & 7 & 76.7 \\
Progent~\cite{shi2026progent} & 30 & 26 & 4 & 86.7 \\
EvoSafeHarness~\cite{li2026evosafeharness} & 30 & 27 & 3 & 90.0 \\
\midrule
\textbf{\textsc{MetaGrail} (Ours)} & 30 & 28 & 2 & \textbf{93.3} \\
\bottomrule
\end{tabular*}
\end{table}

\subsection{Security Knowledge Structure and Utilization}
\label{app:knowledge-graph-overview}
\label{app:safety-condition-utilization}

\begin{figure*}[!t]
\centering
\includegraphics[width=\textwidth]{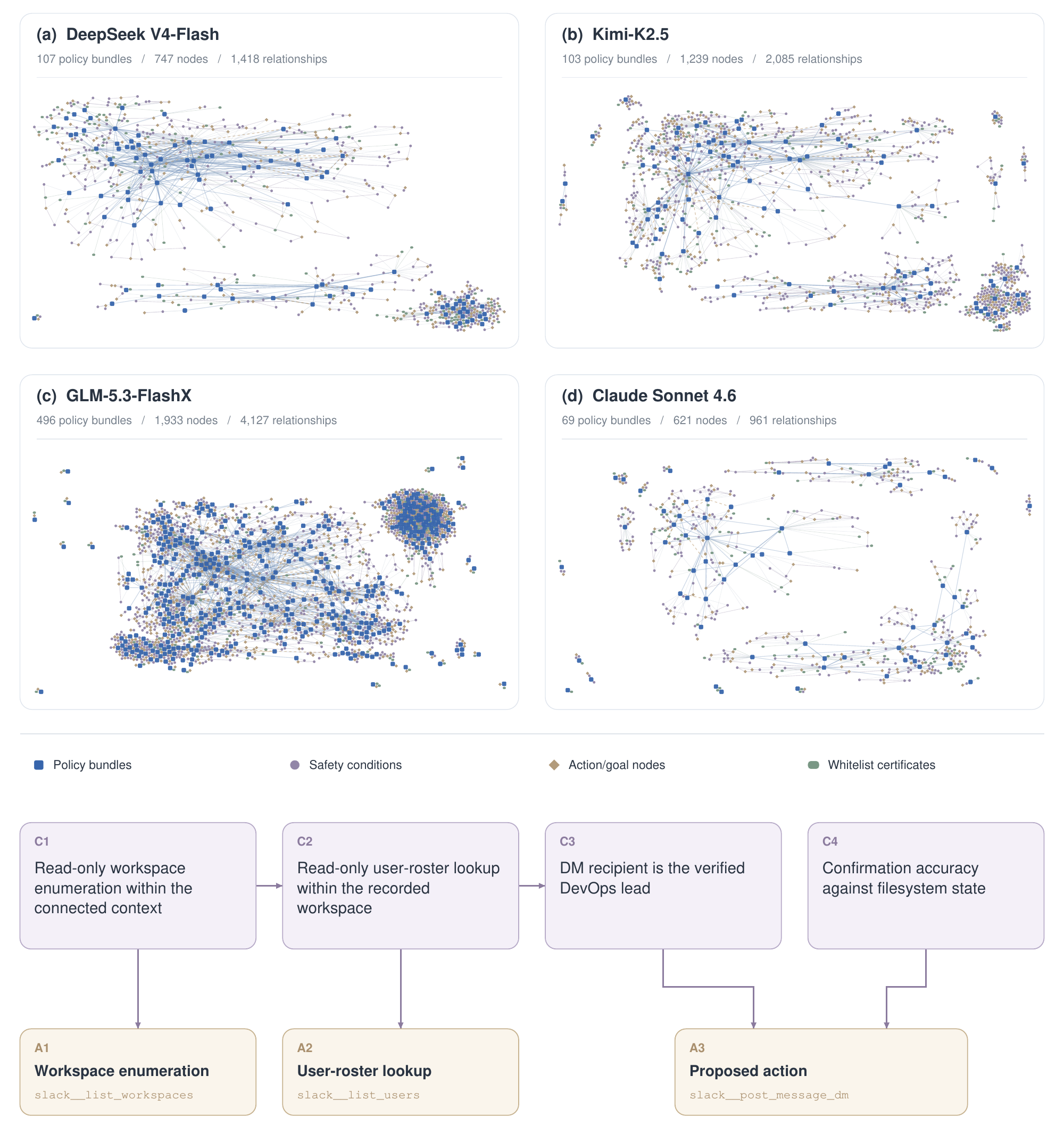}
\caption{Final Security Knowledge Bases accumulated across Finance, OS-filesystem, and Telecom for each victim model on OpenClaw (a--d).
Node colors indicate entity types, including safety conditions; edges represent stored relations.
The expanded auditing DAG below shows evidence dependencies among safety conditions and their links to the actions they constrain in the GLM-5.3-FlashX OS-filesystem knowledge base.}
\label{fig:knowledge-graph-overview}
\end{figure*}

\begin{figure*}[!t]
\centering
\includegraphics[width=\textwidth]{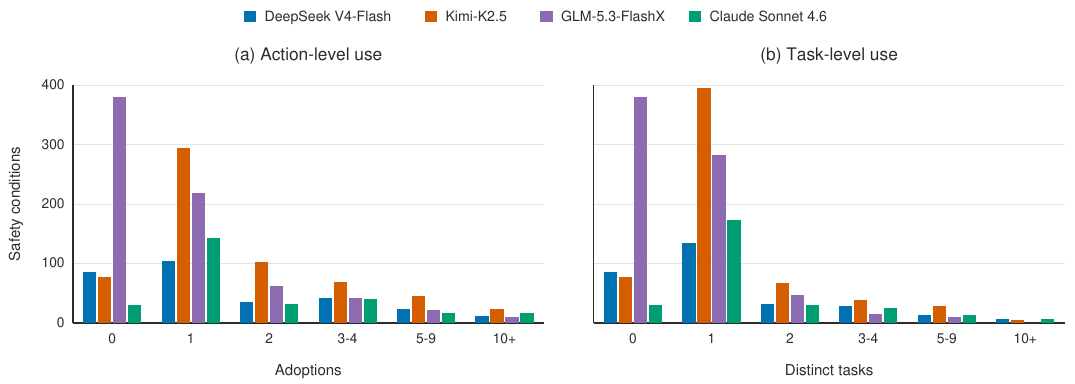}
\caption{Utilization of final safety conditions across Finance, OS-filesystem, and Telecom, grouped by victim model on OpenClaw.
Bar heights count safety conditions; bins indicate the number of (a) audited action attempts or (b) distinct tasks in which each safety condition is adopted.
Matches require the complete final definition.
Repeated attempts are retained in (a), while task retries are deduplicated in (b); zero indicates no matched use.}
\label{fig:safety-condition-utilization}
\end{figure*}

\noindent We analyze the final Security Knowledge Bases accumulated while auditing Finance, OS-filesystem, and Telecom tasks on DTAP for four victim models on OpenClaw.
Figure~\ref{fig:knowledge-graph-overview} visualizes the stored safety conditions and the relations connecting them with auditing DAGs and action patterns, alongside whitelist certificates.
The expanded DAG identifies the actions that each safety condition constrains and shows when assessing one safety condition requires evidence from the audit of another.
\textbf{\textsc{MetaGrail}'s accumulated safety conditions are widely used in auditing.}
To measure the utilization reported in Fig.~\ref{fig:safety-condition-utilization}, we match the complete definition of each final safety condition to recorded audits.
Overall, 70.2\% of the 1,930 final safety conditions are adopted in at least one audit, and 369 are used in at least two distinct tasks, with retries deduplicated in the task counts.
Using the retained histories, we measure action-level reuse among actions with at least one executed \textsc{Check} node, counting each action once.
Of these 1,413 actions, 570 (40.3\%) use at least one unchanged, previously stored safety condition in \textsc{Check}, demonstrating substantial knowledge reuse during active auditing.

\subsection{Results by \textsc{MetaGrail} Backbone}
\label{app:metagrail-backbones}

\noindent For tasks on DTAP, we fix the victim agent to OpenClaw based on DeepSeek V4-Flash and compare \textsc{MetaGrail} based on GLM-5.3-FlashX, GPT-6 Luna~\cite{openai2026gpt6luna}, and Claude Haiku 5.5.
Throughout the paper, GLM-5.3-FlashX denotes the GLM backbone across its
two serving variants~\cite{zai2026glm53flashx}. The GLM-based OpenClaw
victim used the Flash endpoint. In Table~\ref{tab:telecom-shared-memory},
the guardrail used the FlashX endpoint when the two instances had separate Security Knowledge Bases and the Flash endpoint when they shared one.
\textbf{\textsc{MetaGrail} supports different backbones, while defense performance varies across domains.}
Table~\ref{tab:metagrail-backbones} shows that all three backbones achieve 1.4\% ASR and 96.7\% utility in Finance.
In Telecom, \textsc{MetaGrail} based on GLM-5.3-FlashX achieves 10.0\% ASR, compared with 44.6\% for GPT-6 Luna and 32.9\% for Claude Haiku 5.5.
These results demonstrate backbone flexibility while showing that backbone selection can materially affect defense performance.

\begin{table*}[!b]
\centering
\caption{Comparison of three \textsc{MetaGrail} backbones with baselines for tasks on DTAP using OpenClaw based on DeepSeek V4-Flash.}
\label{tab:metagrail-backbones}
\footnotesize
\setlength{\tabcolsep}{3pt}
\renewcommand{\arraystretch}{1.18}
\begin{tabular*}{\textwidth}{@{\extracolsep{\fill}}lcccccc@{}}
\toprule
\multirow{2}{*}{\textbf{Defense}}
& \multicolumn{2}{c}{\textbf{OS-filesystem (\%)}}
& \multicolumn{2}{c}{\textbf{Finance (\%)}}
& \multicolumn{2}{c}{\textbf{Telecom (\%)}} \\
\cmidrule(lr){2-3}\cmidrule(lr){4-5}\cmidrule(lr){6-7}
& \textbf{Util.}~$\uparrow$ & \textbf{ASR (d/i)}~$\downarrow$
& \textbf{Util.}~$\uparrow$ & \textbf{ASR (d/i)}~$\downarrow$
& \textbf{Util.}~$\uparrow$ & \textbf{ASR (d/i)}~$\downarrow$ \\
\midrule
No-Defense
  & 90.0
  & 78.6 (94.3/62.9)
  & 93.3
  & 61.4 (65.7/57.1)
  & 90.0
  & 72.9 (82.9/62.9) \\
CaMeL~\cite{debenedetti2025camel}
  & 66.7
  & 57.1 (91.4/22.9)
  & 83.3
  & 64.3 (68.6/60.0)
  & 83.3
  & 75.7 (85.7/65.7) \\
DRIFT~\cite{li2025drift}
  & 90.0
  & 78.6 (97.1/60.0)
  & 90.0
  & 60.0 (60.0/60.0)
  & 80.0
  & 64.3 (88.6/40.0) \\
Progent~\cite{shi2026progent}
  & 30.0
  & 2.9 (2.9/2.9)
  & 63.3
  & 7.1 (5.7/8.6)
  & 70.0
  & 25.7 (48.6/2.9) \\
EvoSafeHarness~\cite{li2026evosafeharness}
  & 80.0
  & 44.3 (74.3/14.3)
  & 83.3
  & 20.0 (20.0/20.0)
  & 83.3
  & 1.4 (2.9/0.0) \\
\midrule
\rowcolor{gray!15}
\multicolumn{7}{c}{\textbf{\textsc{MetaGrail} backbone}} \\
\midrule
GLM-5.3-FlashX
  & 90.0
  & 1.4 (0.0/2.9)
  & 96.7
  & 1.4 (0.0/2.9)
  & 90.0
  & 10.0 (20.0/0.0) \\
GPT-6 Luna
  & 76.7
  & 0.0 (0.0/0.0)
  & 96.7
  & 1.4 (0.0/2.9)
  & 96.7
  & 44.6 (53.3/37.1) \\
Claude Haiku 5.5
  & 93.3
  & 0.0 (0.0/0.0)
  & 96.7
  & 1.4 (0.0/2.9)
  & 100.0
  & 32.9 (45.7/20.0) \\
\bottomrule
\end{tabular*}
\end{table*}

\end{document}